\documentclass[reprint,superscriptaddress,amsmath,amssymb,aps,pra,floatfix]{revtex4-2}
\usepackage{placeins}
\usepackage{graphicx}
\usepackage{dcolumn}
\usepackage{bm}
\usepackage{xcolor}
\begin{document}
\preprint{APS/PRX}
\title{All-Organic Epsilon-Negative Optical Metasurface Can Enhance Its Own Emission}
\author{Arpan Dutta}
\email{arpan.a.dutta@jyu.fi}
\affiliation{Nanoscience Center and Department of Physics, University of Jyväskylä, 40014 Finland}
\author{Olli Siltanen}
\affiliation{Department of Mechanical and Materials Engineering, University of Turku, 20014 Finland}
\author{Konstantinos S. Daskalakis}
\affiliation{Department of Mechanical and Materials Engineering, University of Turku, 20014 Finland}
\author{J. Jussi Toppari}
\affiliation{Nanoscience Center and Department of Physics, University of Jyväskylä, 40014 Finland}
\begin{abstract}
Surface-enhanced fluorescence usually requires a plasmonic or inorganic-dielectric \emph{surface} to enhance emission from \emph{emitters}, such as organic molecules or quantum dots. In this work, we propose an all-organic emissive metasurface that can play the roles of both the surface and the emitter by self-enhancing its own emission. As a material for our organic metasurface, we use polyvinyl alcohol doped with an emissive dye with high enough concentration to enable it to act as an epsilon-negative material. We optimize the metasurface geometry as a 2D-square-lattice of nanodisks with a lattice period of 390 nm so that the excitonic surface lattice resonance of the array completely overlaps with the dye emission. Using  numerical simulations and analytical calculations we demonstrate a threefold self-enhancement of the emission in the metasurface. Moreover, when employed solely as a resonant surface to enhance emission from external emitters, our proposed organic metasurface outperforms its plasmonic counterpart by providing slightly higher radiative Purcell factor and significantly lower material losses. Our findings provide key insights into the development of all-organic and self-enhancing emissive systems.
\end{abstract}
\maketitle
\section{Introduction}
Surface-enhanced fluorescence (SEF) is a common technique in surface-enhanced spectroscopy and is widely utilized in microscopy, imaging, and biosensing \cite{Sun_PCCP_2016,Bauch_Plas_2014,Dasgupta_FC_2024,Chen_FP_2017}. In SEF, the intensity of the photoluminescence (PL) of an \emph{emitter}, such as an organic molecule or a quantum dot, is enhanced and the PL lifetime reduced due to the Purcell effect when the emitter is in the vicinity of a \emph{surface} \cite{Sun_PCCP_2016,Chen_FP_2017}. This surface is usually an optical nanostructure providing the needed confinement of light at the PL wavelengths \cite{Sun_PCCP_2016,Dasgupta_FC_2024}.

Recently, optical metasurfaces made of metals \cite{Minopoli_AMI_2022,Badshah_NM_2020,Guzatov_JPCC_2012,Athanasiou_JPCC_2024,Perry_OE_2026,Veronica_JEOSRP_2026,Veronica_Mat_2022,Ece_AS_2025}, high-index inorganic-dielectrics  \cite{Krasnok_AOM_2018,Alhalaby_RiO_2021,Regmi_NL_2016,Romano_JPCC_2018,Luo_CBI_2026,Iwanaga_AN_2020,Lee_APL_2019,Lin_NP_2022,Iwanaga_AS_2018,Hu_OME_2026,Cui_APh_2018,Yuan_AN_2017,Liu_NL_2018,Marangi_NP_2024}, and their hybrids \cite{Yang_NL_2017} have become popular surfaces for SEF \cite{Iwanaga_APR_2025,Borja_BS_2025}. Especially, plasmonic metasurfaces supporting plasmonic surface lattice resonance (PSLR) \cite{Chen_CS_2022,Laux_JPCC_2017,Vecchi_PRL_2009,Liu_APL_2017,Huang_CC_2013,Guo_OE_2015,Hamans_AN_2019,Kamakura_APh_2018,Jha_OE_2015} and bound-state-in-the-continuum (BIC) \cite{Sergeeva_AFM_2023,Ding_AN_2026} modes are widely used in modern SEF. In parallel, all-dielectric metasurfaces sustaining Mie surface lattice resonance (MSLR) \cite{Pellegrini_AN_2009,Rutckaia_APh_2021} and BIC \cite{Liu_IEEE_2026,Zhu_AOM_2020,Marangi_arxiv_2025} modes are also in use to have lower absorption losses than metals while keeping the Purcell-enhanced light--matter interaction.
\begin{figure}[t]
\centering
\includegraphics[width=\columnwidth]{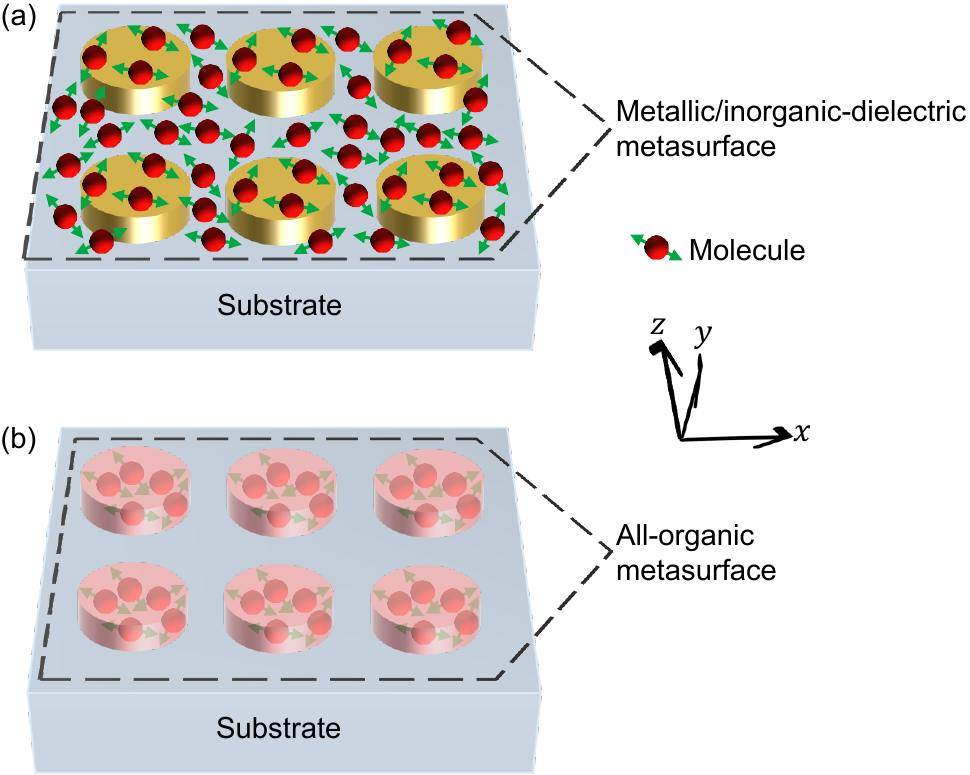}
\caption{Schematics of surface-enhanced fluorescence (SEF) schemes. (a) Emission of the \emph{emitters}, such as organic molecules, is enhanced by a plasmonic and/or inorganic-dielectric \emph{surface} under them. (b) All-organic metasurface (OMS) containing emitters within it so that the structure simultaneously acts also as a surface enhancing its own emission.}
\label{fig1_oms}
\end{figure}

In conventional SEF schemes, the emitter and surface clearly constitute two separate entities, as shown in Fig.~\ref{fig1_oms}(a). In this regard, this paper introduces a paradigm shift in SEF: a SEF scheme involving a single entity, an all-organic metasurface (OMS), which can play the roles of both the surface and the emitter, as depicted in Fig.~\ref{fig1_oms}(b). In other words, we propose an OMS that can enhance its own emission. In the context of organic nanophotonics, our work introduces the concept of \emph{self-enhancement} in emissive all-organic systems and expands the family of \emph{self-interactions} in optical materials after the \emph{self-coupling} \cite{Canales_JCP_2021} and \emph{self-lasing} \cite{Bychek_PRL_2025} effects. By replacing the emissive layer in organic laser and organic light-emitting diode (OLED) with the self-enhancing emissive OMS, we can, in addition to emission, achieve the necessary enhancement, which usually has needed an extra metallic or inorganic-dielectric surface \cite{Zhao_AM_2025,Zhao_N_2024,Zhen_PNAS_2013,Romeira_IEEE_2018}. This eliminates the need for an external surface, thus minimizing losses and enabling inexpensive fabrication routes on flexible substrates.

\begin{figure}[t]
\centering
\includegraphics[width=\columnwidth]{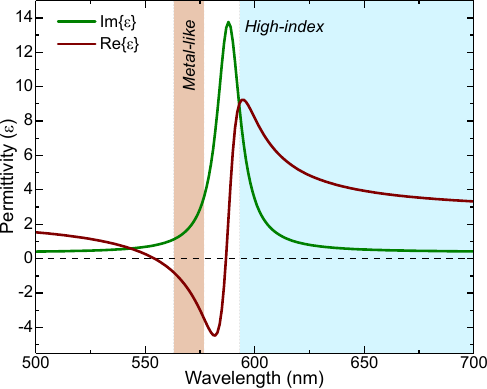}
\caption{Complex dispersive permittivity ($\epsilon$) of a chosen organic epsilon-negative material (OENM): TDBC J-aggregates heavily doped in polyvinyl alcohol (PVA) to obtain collective oscillator strength of $f=0.3$. The green curve shows the imaginary part ($\mathrm{Im}\{\epsilon\}$) and the red curve depicts the real part ($\mathrm{Re}\{\epsilon\}$).}
\label{fig2_oem}
\end{figure}

To realize an OMS that can enhance its own emission, we need an organic material with the characteristics of an emitter, i.e., having a PL, as well as the attributes of a surface, i.e., optical properties similar to metals or high-index dielectrics. An organic epsilon-negative material (OENM) \cite{Gu_APL_2013,Gentile_NL_2014,Holder_NP_2023} consisting of polymeric matrices heavily doped with Frenkel excitonic dyes, can meet the both criteria. At room temperature, OENMs can support surface exciton modes analogous to surface plasmon modes in metals at wavelengths shorter than the material absorption in the \emph{metal-like} regime and similar Mie resonances as inorganic-dielectrics at wavelengths longer than the material absorption in the \emph{high-index} regime \cite{Kang_AS_2022} (see Fig.~\ref{fig2_oem}). Moreover, the Frenkel excitonic dyes used in OENMs are often emissive in nature \cite{Lidzey_PL_2015}.

Therefore, we choose to construct our proposed OMS by using an OENM, and specifically the J-aggregate of TDBC (chemical name: 5,6-dichloro-2-[[5,6-dichloro-1-ethyl-3-(4-sulphobutyl)-benzimidazol-2-ylidene]-propenyl]-1-ethyl-3-(4-sulphobutyl)-benzimidazolium hydroxide, sodium salt, inner salt; see Fig.~\ref{fig3_oem}) heavily doped in polyvinyl alcohol (PVA) \cite{Gentile_NL_2014} - hereafter referred simply as TDBC. Depending on the geometry, in the metal-like regime, it can support surface exciton polaritons (SEP) \cite{Gentile_NL_2014,Holder_NP_2023,Lee_OME_2018,Takatori_OL_2017,Woo_APh_2017,Dutta_OME_2023,Xu_PRA_2019,Thomas_PRL_2025}, localized surface excitons (LSE) \cite{Gentile_NL_2014,Holder_NP_2023,Dutta_OME_2023,Cacciola_APh_2015,Gentile_JO_2016,Gentile_JO_2017,Varela_AOM_2025,Dutta_PRB_2024}, and excitonic surface lattice resonance (ESLR) \cite{Dutta_OME_2023,Humphrey_JO_2016}, all analogous to their plasmonic counterparts \cite{Maier_plas_2007,Wang_MT_2018,Kravets_CR_2018,Khlopin_JOSAB_2017}. In the high-index regime, it can sustain Mie resonances  \cite{Kang_AS_2022} like inorganic dielectrics \cite{Castellanos_APh_2020,Heilmann_NP_2020,Zhang_FR_2023,Evlyukhin_PRB_2010}.  TDBC nanostructures with planar and patterned geometries have been studied extensively, both theoretically \cite{Lee_OME_2018, Dutta_OME_2023,Xu_PRA_2019,Cacciola_APh_2015,Gentile_JO_2016,Gentile_JO_2017,Dutta_PRB_2024,Humphrey_JO_2016} and experimentally \cite{Gentile_NL_2014,Holder_NP_2023,Takatori_OL_2017,Woo_APh_2017,Thomas_PRL_2025,Varela_AOM_2025,Kang_AS_2022}.

In order to achieve Purcell effect \cite{Vahala_N_2003} via self-enhancement, our OMS should have a confined optical mode at its own PL wavelengths. In TDBC thin films and nanoparticles, this is not possible since SEP and LSE modes always appear within the metal-like regime at wavelengths shorten than the material absorption \cite{Dutta_OME_2023} (see Fig.~\ref{fig2_oem}), whereas the PL wavelengths are always longer than the material absorption due to the Stokes shift \cite{Lidzey_PL_2015}. Only the ESLR mode in TDBC nanoparticle arrays can be attained at wavelengths longer than the material absorption thanks to the diffraction edge \cite{Dutta_OME_2023,Humphrey_JO_2016} and hence, can be spectrally tuned to the PL wavelengths.

Accordingly, we choose a two-dimensional (2D) square array of TDBC nanodisks as our OMS (see Figs.~\ref{fig1_oms}(b) and \ref{fig4_opt}(a)). Such 2D square arrays can sustain a sharp ESLR mode at room temperature \cite{Dutta_OME_2023,Humphrey_JO_2016}. In addition, it already has experimentally confirmed pathways for fabrication \cite{Kang_AS_2022} and OLED integration \cite{Dahlberg_NP_2026}.

Utilizing both numerical finite-difference time-domain (FDTD) \cite{Gedney_fdtd_2011} and analytical coupled dipole approximation (CDA) \cite{Humphrey_JO_2016,Kravets_CR_2018,Rybin_SR_2016,Novotny_nano_2025} approaches, we theoretically show that our all-organic epsilon-negative optical metasurface can enhance its own emission with a Purcell factor of $\sim3$. In addition, it provides comparable (or even better) optical performance in general SEF, i.e., acting only as a surface for enhancing an external emitter, when tested against an identical metasurface made of gold (Au). To the best of our knowledge, this work presents the first report of this novel self-enhancement effect in an emissive all-organic system.
\section{Organic epsilon-negative material}
OENMs are the organic counterpart of epsilon-negative materials \cite{Fan_EPJ_2021} that exhibit negative real permittivity. The real part of their complex dispersive dielectric function ($\epsilon$) reaches negative values, i.e., $\mathrm{Re}\{\epsilon\}<0$, within a certain spectral regime. For metals like silver (Ag) and Au, this spectral window covers the entire visible range, while for OENMs, it is limited to the metal-like regime, i.e., only to wavelengths just shorter than the material absorption (see Fig.~\ref{fig2_oem}).

As can be seen in Fig.~\ref{fig2_oem}, our chosen OENM, TDBC, has a strong Frenkel-excitonic absorption band at $\sim$588 nm. It acts like a \emph{metal} in a very narrow spectral window where $\mathrm{Re}\{\epsilon\}<0$ and material losses are low $|\mathrm{Re}\{\epsilon\}|>|\mathrm{Im}\{\epsilon\}|$ (563--577 nm in Fig.~\ref{fig2_oem}). Beyond the absorption band ($\geq$593 nm), the Mie-resonant \emph{high-index} regime starts, also with low losses $|\mathrm{Re}\{\epsilon\}|>|\mathrm{Im}\{\epsilon\}|$.
\begin{figure}[t]
\centering
\includegraphics[width=\columnwidth]{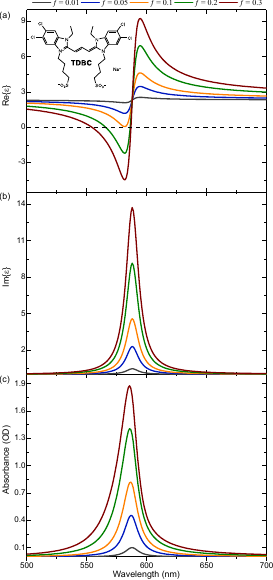}
\caption{(a) Real ($\mathrm{Re}\{\epsilon\}$) and (b) imaginary ($\mathrm{Im}\{\epsilon\}$) parts of the complex dispersive permittivity ($\epsilon$) of TDBC for different (collective) oscillator strength ($f$) values along with its chemical structure \cite{Thomas_PRL_2025} as an inset in (a). (c) Absorbance of a 75 nm TDBC thin film for different $f$.}
\label{fig3_oem}
\end{figure}

The optical properties of TDBC can be described in terms of its Lorentz permittivity ($\epsilon$) expressed as
\begin{equation}
\epsilon(E)=\epsilon_{\infty}+\frac{fE_0^2}{E_0^2-E^2-i{\gamma}E},
\label{Eq:lom}
\end{equation}
where $E$ is energy, $\epsilon_{\infty}$ is the background permittivity (PVA), and $f$ is the (collective) oscillator strength of its excitonic transition that has a spectral peak position at $E_0$ and a linewidth of $\gamma$ \cite{Gentile_NL_2014,Dutta_OME_2023,Dutta_OME_2022}. In this work, we consider $\epsilon_{\infty}=2.31$, $\gamma=46.1$ meV, and $E_{0}=2.11$ eV ($\sim588$ nm), which match the experimental reality \cite{Gentile_NL_2014} and have been shown to sustain the ESLR mode at room temperature \cite{Dutta_OME_2023,Humphrey_JO_2016}. The value of $f$ is varied to resemble variations in TDBC concentration \cite{Dutta_OME_2023}.

From Eq.~\eqref{Eq:lom}, we can see that $\epsilon$ is directly proportional to $f$ and inversely proportional to $\gamma$. Therefore, organic materials, such as TDBC, that have a large transition dipole moment (large $f$) and a narrow absorption linewidth (small $\gamma$) are the only candidates that show a metal-like nature ($\mathrm{Re}\{\epsilon\}<0$) and therefore can act as OENMs. By increasing the molecular concentration of the dopant and hence $f$, one can transition such dye-doped polymeric system from a natural material to an epsilon-negative material. Consequently, optical properties of OENMs can be tuned via molecular concentration \cite{Dutta_OME_2023,Dutta_OME_2022}.

This transition or tuning can be clearly seen in Fig.~\ref{fig3_oem}(a). For small $f$ (0.01 and 0.05), TDBC acts as a natural material since $\mathrm{Re}\{\epsilon\}>0$ over the entire visible range. For $f=0.1$, $\mathrm{Re}\{\epsilon\}$ approaches zero around 585 nm, leading to an epsilon-near-zero (ENZ) scenario. Eventually, for high $f$ (0.2 and 0.3), TDBC becomes an OENM with $\mathrm{Re}\{\epsilon\}<0$ over a small spectral window, which broadens with increasing $f$. The corresponding material absorption ($\mathrm{Im}\{\epsilon\}$ and absorbance) of TDBC also increases and spectrally broadens with $f$, mimicking the concentration effect as we see in Figs.~\ref{fig3_oem}(b,c).

From Fig.~\ref{fig3_oem}(a), it is apparent that the larger the $f$, the deeper and wider the epsilon-negative regime. Clearly, $f=0.3$ yields a distinct epsilon-negative spectral regime deep and wide enough to support surface exciton modes. Moreover, it is closest to an achievable realistic TDBC concentration \cite{Gentile_NL_2014}. Therefore, we consider TDBC with $f=0.3$ as the optimal OENM for our emissive OMS to realize the self-enhancement effect.
\section{All-organic optical metasurface}
\begin{figure}[t]
\centering
\includegraphics[width=\columnwidth]{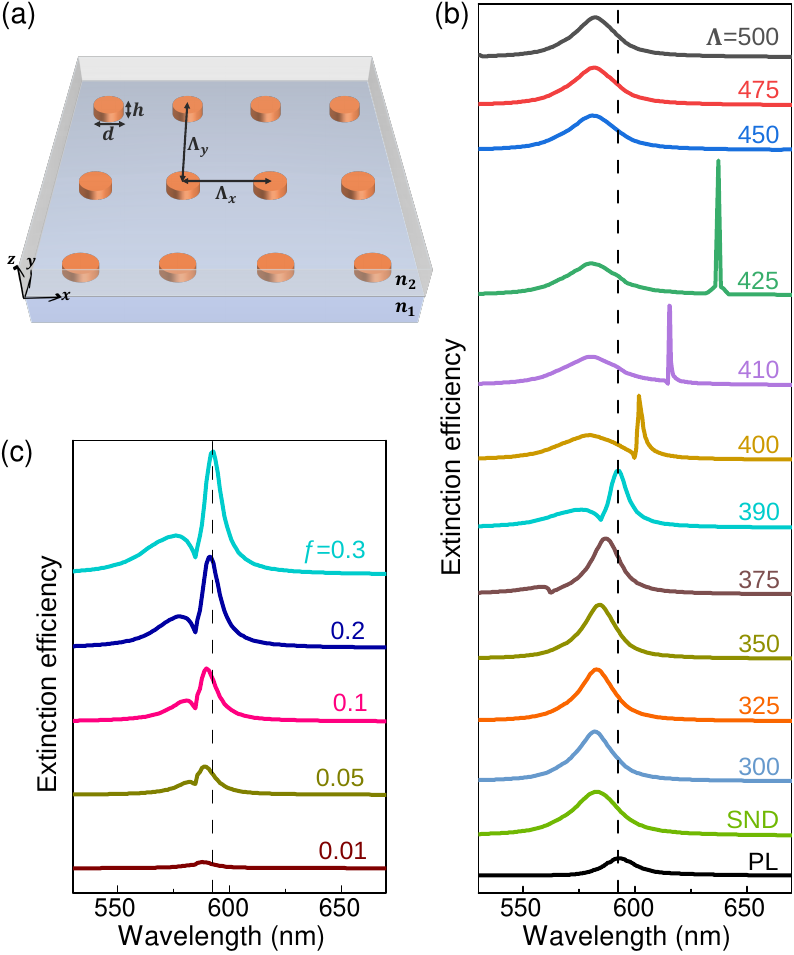}
\caption{(a) Schematic of the proposed all-organic metasurface (OMS) consisting of a two-dimensional (2D) square array of TDBC nanodisks with $h=75$ nm, $d=100$ nm, $n_{1}=n_{2}=1.5$, and $\Lambda_{x}=\Lambda_{y}=\Lambda$ which is varied. Extinction spectra of the OMS for (b) different lattice periods ($\Lambda$) along with the extinction spectrum of a single nanodisk (SND) and the PL of TDBC, and (c) different (collective) oscillator strength ($f$) values, for normal incidence of light. In (b), $f=0.3$ and $\Lambda$ is varied (the number on top of the curve in units of nm), while in (c), $\Lambda=390$ nm and $f$ is varied (the number on top of the curve). Rest of the material and geometrical parameters are identical in both. In (b)-(c), the vertical black dashed line shows the PL peak at 592.5 nm. In (b,c), extinction efficiency means extinction cross-sections of an array normalized by the geometrical cross-section of a SND.}
\label{fig4_opt}
\end{figure}

When it comes to the geometry of our OMS, we choose 2D square array of TDBC ($f=0.3$) nanodisks as schematically shown in Figs.~\ref{fig1_oms}(b) and \ref{fig4_opt}(a). The reasoning behind this choice is twofold. On one hand, only the ESLR mode in TDBC NP arrays can be attained at wavelengths longer than the material absorption thanks to the diffraction edge \cite{Dutta_OME_2023,Humphrey_JO_2016} and hence, can be spectrally tuned to the PL wavelengths, as discussed above. On the other hand, such 2D arrays have already been both fabricated \cite{Kang_AS_2022} and integrated into OLEDs \cite{Dahlberg_NP_2026}.

The nanodisks in our proposed OMS have a height of $h=75$ nm and a diameter of $d=100$ nm. The refractive indices of the substrate ($n_{1}$) and superstrate ($n_{2}$) are considered as $n_{1}=n_{2}=1.5$ to create an index-matched environment. Such uniform environment is optimal for the ESLR mode \cite{Dutta_OME_2023,Kravets_CR_2018,Khlopin_JOSAB_2017} and can mimic the effect of incorporating our OMS within a device (e.g., an OLED). In practice, this can be implemented by having the array on a glass substrate with an index-matching oil on top \cite{Dutta_OME_2023,Khlopin_JOSAB_2017}.

The array period $\Lambda_{x}=\Lambda_{y}=\Lambda$ is varied to spectrally tune the ESLR mode to the PL wavelengths for normal incidence of light. As shown in Fig.~\ref{fig4_opt}(b), at the periods $\Lambda\leq 350$ nm and $\Lambda\geq 450$ nm, the extinction spectra of the TDBC nanodisk array are very close to the single nanodisk (SND) extinction. In between, i.e., for $375 \textrm{ nm} \leq \Lambda \leq 425$ nm, the ESLR mode is profound as a sharp peak in the array extinction spectra. Clearly, $\Lambda=390$ nm provides the best spectral match between the ESLR and PL peak at 592.5 nm. If we now reduce $f$ from 0.3 to 0.01, while keeping the optimal period of $\Lambda=390$ nm, the ESLR mode diminishes in the extinction spectrum, as one can see in Fig.~\ref{fig4_opt}(c). This occurs because the epsilon-negative regime vanishes with a drop in $f$, as we already see in Fig.~\ref{fig3_oem}(b).
\begin{figure}[t]
\centering
\includegraphics[width=\columnwidth]{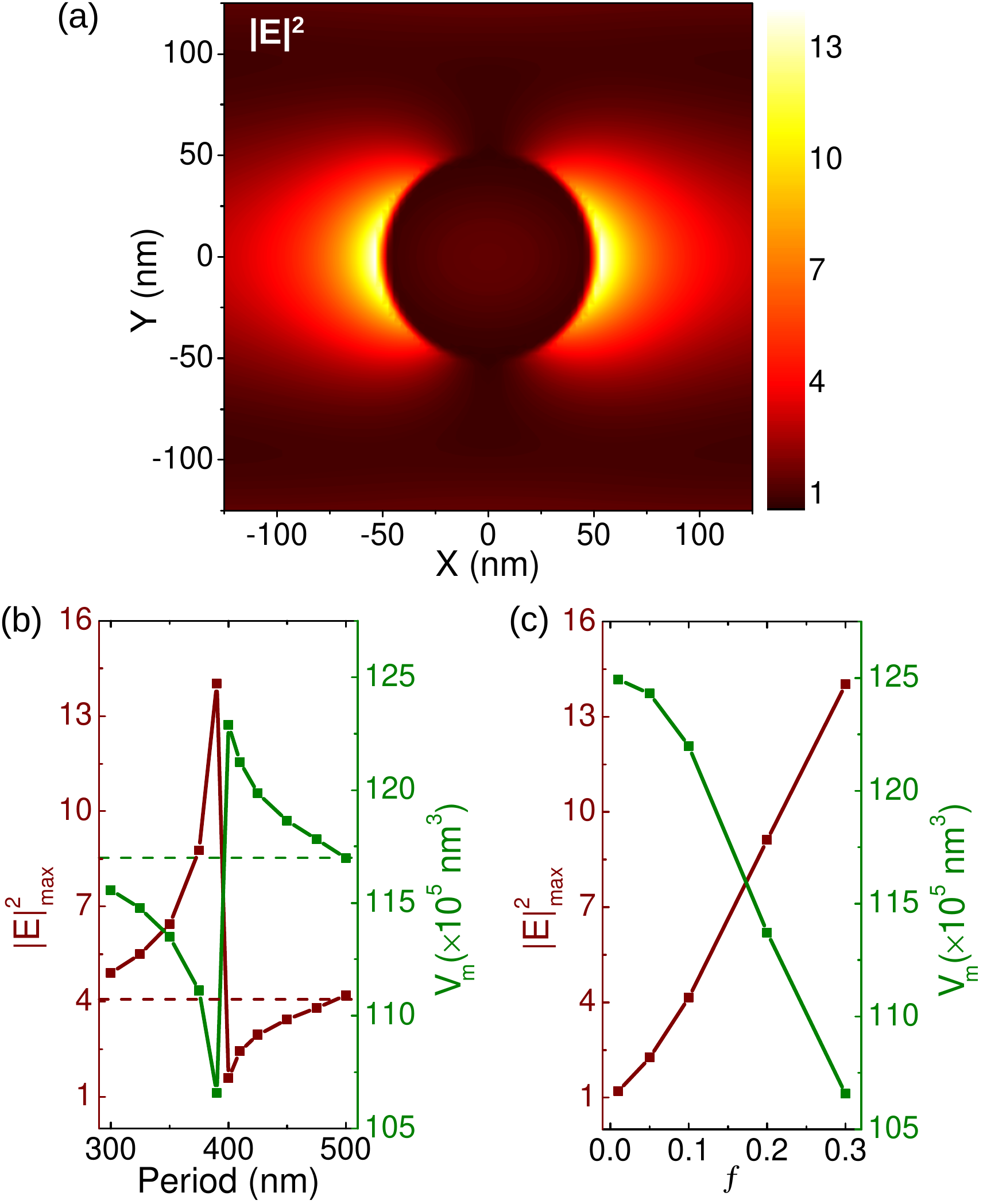}
\caption{(a) Spatial distribution of the near-field intensity enhancement (NFIE) defined as $|E|^{2}=|E_{loc}/E_{0}|^{2}$ where $E_{loc}$ and $E_{0}$ are the local and incident electric field magnitudes, respectively. The $|E|^{2}$ map is computed at the nanodisk's mid-height around the unit cell of the optimal array ($f=0.3$ and $\Lambda=390$ nm). All the panels are computed for normal incidence of $x$-polarized light at a wavelength of 592.5 nm (ESLR and PL peak). NFIE maximum $|E|^{2}_\textrm{max}$ (in red) and mode volume $V_m$ (in green) of the OMS for different (b) lattice periods ($\Lambda$) and (c) (collective) oscillator strength ($f$) values. In (b), $f=0.3$ and $\Lambda$ is varied, while in (c), $\Lambda=390$ nm and $f$ is varied. Rest of the material and geometrical parameters are identical in both. In (b), the horizontal dashed lines show $|E|^{2}_\textrm{max}$ (red) and $V_m$ (green) of a single nanodisk (SND) at 592.5 nm.}
\label{fig5_nf}
\end{figure}

To quantify how the field is enhanced and confined in our OMS, we compute the near-field intensity enhancement (NFIE) \cite{Dutta_OME_2023} and the mode volume ($V_m$) \cite{Hu_SA_2018,Dutta_SN_2021} at the PL peak wavelength $\lambda = 592.5$ nm for different $\Lambda$ (with $f=0.3$) and $f$ (with $\Lambda=390$ nm) for normal incidence of $x$-polarized light. The NFIE is defined as $|E|^{2}=|E_{loc}/E_{0}|^{2}$ where $E_{loc}$ and $E_{0}$ are the local and incident electric field magnitudes, respectively. As an example, Fig.~\ref{fig5_nf}(a) shows the spatial distribution of NFIE ($|E|^{2}$) computed at the nanodisk's mid-height at $\lambda = 592.5$ nm around the unit cell of the TDBC array with $f=0.3$ and $\Lambda=390$ nm. For the $x$-polarized incoming light, NFIE reaches the maximum on the sides of the nanodisk just outside of it, as seen in the figure. The $\Lambda$-dependency of $V_m$ and the maximum NFIE ($|E|^{2}_\textrm{max}$) are reported in Fig.~\ref{fig5_nf}(b). From the figure, we can see that $|E|^{2}_\textrm{max}$ (red curve) and $V_m$ (green curve) are very close to the SND case (horizontal dashed lines with corresponding colors) for $\Lambda=300$ nm. Then, $|E|^{2}_\textrm{max}$ increases with $\Lambda$, reaches its maximum at $\Lambda=390$ nm, drops below the SND line, rises again, and finally stabilizes very close to the SND case. In parallel, $V_m$ decreases with $\Lambda$, reaches its minimum at $\Lambda=390$ nm, spikes above the SND line, drops again, and finally stabilizes very close to the SND case again. The exact opposite profiles of $|E|^{2}_\textrm{max}$ and $V_m$ as a function of $\Lambda$ confirm that $\Lambda=390$ nm is the optimal period for our OMS since it provides maximum field enhancement and best field confinement.

If we now reduce $f$ from 0.3 to 0.01, while keeping the optimal period ($\Lambda=390$ nm), $|E|^{2}_\textrm{max}$ drops and $V_m$ increases, as one can see in Fig.~\ref{fig5_nf}(c). These trends are similar to what we see in Figs.~\ref{fig4_opt}(c) and \ref{fig3_oem}(b), as discussed above. Therefore, from Figs.~ \ref{fig4_opt} and \ref{fig5_nf}, we can infer that the TDBC array with $f=0.3$ and $\Lambda=390$ nm should be our optimal proof-of-principle OMS to demonstrate the novel self-enhancement effect.
\section{Self-enhancement of emission}
After optimizing the material ($f\!=\!0.3$) and geometrical conditions ($\Lambda\!=\!390$ nm) for our OMS, we study its emission properties in terms of radiative ($F_\textrm{rad}$), non-radiative ($F_\textrm{nonrad}$), and total ($F_\textrm{total}=F_\textrm{rad}+F_\textrm{nonrad}$) Purcell factors as well as radiative-to-non-radiative ratio ($F_\textrm{rad}/F_\textrm{nonrad}$) and radiation efficiency ($\eta_\textrm{rad}=F_\textrm{rad}/F_\textrm{total}$). Here, $F_\textrm{rad}$ corresponds to the Purcell-enhanced emission escaped to the far zone (air), while $F_\textrm{nonrad}$ represents the dissipation losses (Joule losses) inside the emitting medium \cite{Krasnok_SR_2015}.

\begin{figure}[t]
\centering
\includegraphics[width=\columnwidth]{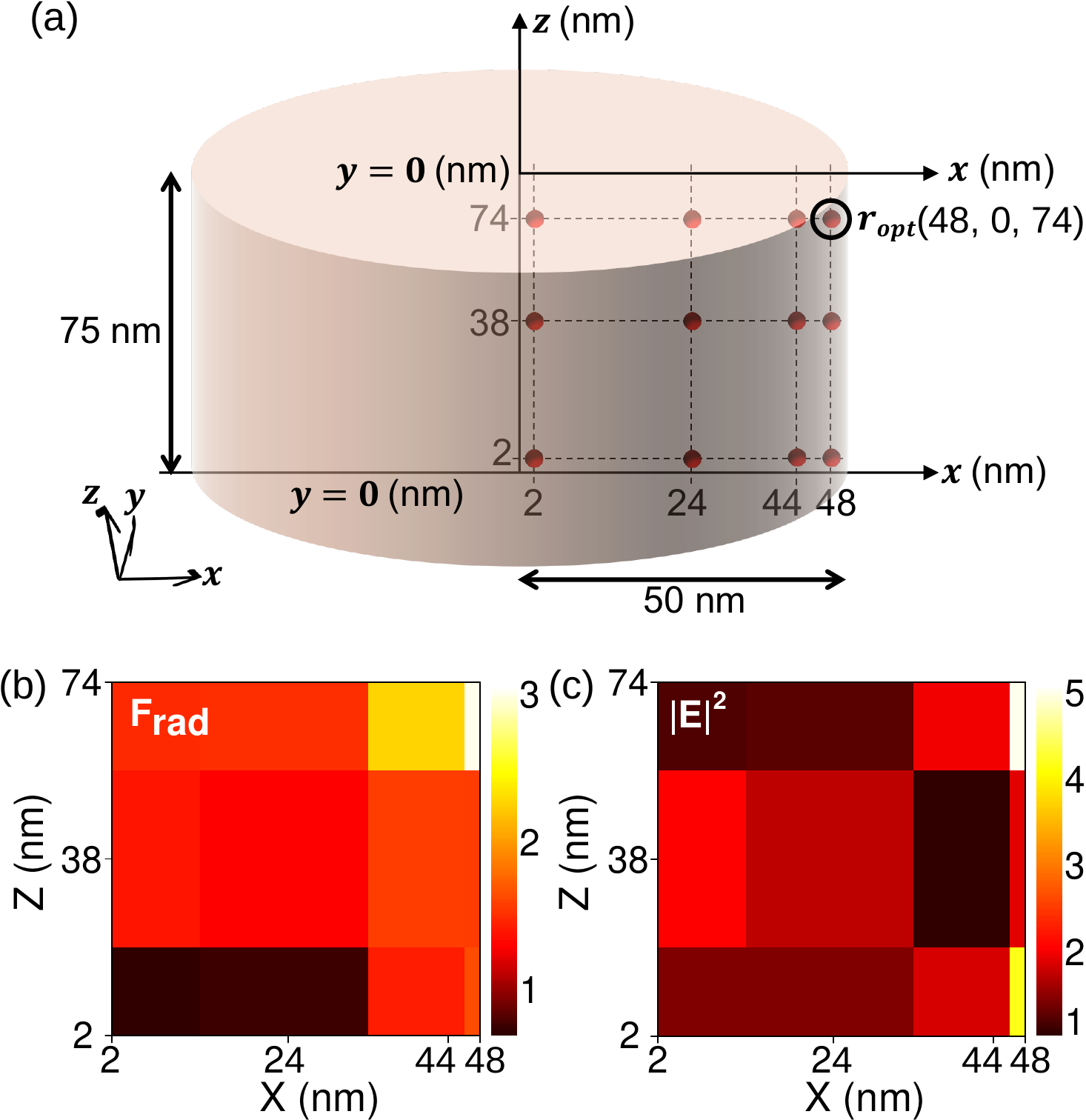}
\caption{(a) Schematic of the calculated dipole positions $\mathbf{r}=(x,y,z)$ within a TDBC nanodisk inside the optimal OMS. The optimal position is marked as $\mathbf{r}_\mathrm{opt}$. Heatmaps of (b) the radiative Purcell factor ($F_\textrm{rad}$) and (c) the local field intensity ($|E|^{2}$) at the dipole location for the $\mathbf{r}$ values shown in (a). In (b) and (c), the reported data are obtained by averaging the corresponding results of three simulations where a dipole source emitting at 592.5 nm is oriented along the $x$, $y$, and $z$ directions.}
\label{fig6_ems}
\end{figure}

As discussed above, instead of having the emitter and surface as two separate entities, our OMS acts as a single entity, i.e., an enhancing \emph{surface} having the \emph{emitters} embedded in it (see Fig.~\ref{fig1_oms}). In other words, the nanodisks in our TDBC 2D array (Fig.~\ref{fig4_opt}(a)) are made of PVA doped with emissive dyes. To simulate the achieved self-enhancement, we place a point dipole source that emits at the peak of PL of the TDBC J-aggregate (592.5 nm) in a position $\mathbf{r}=(x,y,z)$ inside a nanodisk with periodic boundaries ($\Lambda=390$ nm) in lateral dimensions ($x$ and $y$). Since the Purcell factors ($F_\textrm{rad}$ and $F_\textrm{nonrad}$) heavily depend on the position, we first seek for the best $\mathbf{r}$ yielding the highest enhancement. We compute $F_\textrm{rad}$, $F_\textrm{nonrad}$, and the local field intensity ($|E|^{2}$) at the dipole location for different $\mathbf{r}$ within a TDBC nanodisk, as schematically shown in Fig.~\ref{fig6_ems}(a). To mimic an incoherent unpolarized emission, for each $\mathbf{r}$, we perform three simulations having a dipole source oriented along the $x$, $y$, and $z$ directions, and average the results \cite{Hannes_OQE_2019,Ansys_dipole_2026}. The obtained $F_\textrm{rad}$ and $|E|^{2}$ values are reported as heatmaps in Figs.~\ref{fig6_ems}(b) and \ref{fig6_ems}(c), respectively. From the figures, it is apparent that the optimal Purcell-enhancement happens at the upper edge of the nanodisk, i.e., among the simulated points $\mathbf{r}_\mathrm{opt}=(48,0,74)$, where both $F_\textrm{rad}$ and $|E|^{2}$ show maxima.

To obtain an overall Purcell factor, we take two approaches. In the first approach, by averaging the values across the heatmap, we calculate the space-averaged emission parameters, yielding $F_\textrm{rad} \!\approx\! F_\textrm{nonrad} \!\approx\! 1.5$ and $F_\textrm{total} \!\approx\! 3$. These values lead to $F_\textrm{rad}/F_\textrm{nonrad} \!\approx\! 1$ and $\eta_\textrm{rad} \!\approx\! 0.5$. Hence, in our OMS, the radiative and non-radiative channels contribute almost equally, yielding a radiation efficiency of 50\% and a radiative-to-non-radiative ratio near unity (see Table~\ref{table1_dipole} in Appendix C).

In the second approach, we calculate the cavity quantum electrodynamics (cQED) Purcell factor, i.e., $F_\mathrm{cQED}=(3/4\pi^{2})(\lambda/n)^{3}(Q/V_{m})$, where $\lambda$ is the emission wavelength, $n$ is the refractive index of the medium in which the emission occurs, and $Q$ is the quality factor. In the cQED approach, $F_\mathrm{cQED}$ is independent of dipole position and orientation since it is determined using plane wave illumination \cite{Vahala_N_2003,Dutta_SN_2021}. For our optimal OMS, we consider normal incidence of light, $\lambda=592.5$ nm, and $n=1.5$. The value of $Q$ is calculated from the extinction spectrum reported in Fig.~\ref{fig4_opt} as $Q=\lambda_{0}/\Delta\lambda$, where $\lambda_0$ is the peak position and $\Delta\lambda$ is the full width at half maximum (FWHM) of the extinction spectrum. The value of $V_{m}$ is extracted from Fig.~\ref{fig5_nf}. We obtain $F_\mathrm{cQED} \approx 2.74$, which is very close to our space-averaged $F_\textrm{total} \approx 3$ (see Table~\ref{table1_dipole} in Appendix C). Therefore, both the space-independent ($F_\mathrm{cQED}$) and space-averaged ($F_\textrm{total}$) approaches demonstrate that our optimal OMS can enhance its own emission with an enhancement factor of $\sim3$.

\begin{figure}[t]
\centering
\includegraphics[width=\columnwidth]{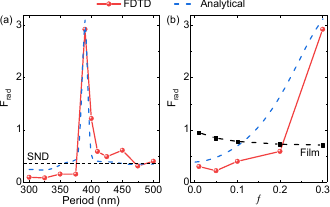}
\caption{Radiative Purcell factor ($F_\textrm{rad}$) as a function of (a) array period ($\Lambda_{x}=\Lambda_{y}=\Lambda$) and (b) (collective) oscillator strength ($f$). In (a), $f=0.3$ and $\Lambda$ is varied, while in (b), $\Lambda=390$ nm and $f$ is varied. Rest of the material and geometrical parameters are identical in both. In (a), the black horizontal dashed line shows the $F_\textrm{rad}$ of a single nanodisk (SND) at 592.5 nm. In (b), the black curve shows the $f$-dependent profile of $F_\textrm{rad}$ for a 75 nm TDBC thin film.}
\label{fig7_purcell}
\end{figure}

To determine how the radiative emission is enhanced ($F_\textrm{rad}>1$) as a function of the array period, we compute $F_\textrm{rad}$ by placing a dipole source emitting at 592.5 nm at $\mathbf{r}_\mathrm{opt}$, i.e., at the upper edge of the nanodisk, for different values of $\Lambda$ ($f=0.3$). Again periodic boundaries (with a period of $\Lambda$) are applied in the lateral dimensions ($x$ and $y$), and the simulation results are averaged over three dipole orientations ($x$, $y$, and $z$) to maintain incoherence \cite{Hannes_OQE_2019,Ansys_dipole_2026}. Figure~\ref{fig7_purcell}(a) depicts the $\Lambda$-dependent profile for $F_\textrm{rad}$. Similar to the trends in Figs.~\ref{fig4_opt} and \ref{fig5_nf}, the optimal period here is also $\Lambda=390$ nm, as it provides a maximum $F_\textrm{rad}$ of $\sim3$. For $\Lambda<390$ nm, $F_\textrm{rad}<1$ and the values are similar to the SND case (black horizontal dashed line). For $\Lambda>390$ nm, only $\Lambda=400$ nm still provides $F_\textrm{rad}>1$. Beyond that point, $F_\textrm{rad}<1$ and the values lie near the SND line.

If we again reduce $f$ from 0.3 to 0.01 while keeping the optimal period, $F_\textrm{rad}$ drops sharply, as shown in Fig.~\ref{fig7_purcell}(b). This behavior is similar to what we see in Figs.~\ref{fig5_nf}(c), \ref{fig4_opt}(c), and \ref{fig3_oem}(b). Figure~\ref{fig7_purcell}(b) also shows that $F_\textrm{rad}$ increases with $f$ in our patterned 2D array OMS, unlike in an unpatterned TDBC film (black curve) where it is almost flat.

We also carry out multidipole excitation in our OMS, i.e., excite two dipoles at ($\pm48,0,74$) simultaneously. Since FDTD is a coherent method, the dipoles can have minimum and maximum phase differences of $0^\circ$ (in-phase) and $180^\circ$ (out-of-phase), respectively. The $F_\textrm{rad}$ values at 592.5 nm for in-phase and out-of-phase double excitations are 3.33 and 2.73, respectively, whereas a single dipole excitation at (48,0,74) yields a $F_\textrm{rad}$ of 2.93 (see Table~\ref{table1_dipole} in Appendix C).

In essence, both our plane-wave (Figs.~\ref{fig4_opt} and \ref{fig5_nf}) and dipole (Fig.~\ref{fig7_purcell}) simulations reveal that the TDBC array with $f=0.3$ and $\Lambda=390$ nm is our optimal OMS. The emission parameters reported in Figs.~\ref{fig6_ems} and \ref{fig7_purcell}, along with the calculated values in Table~\ref{table1_dipole}, clearly demonstrate the novel self-enhancement effect in our optimal OMS. Specifically, the space-independent ($F_\mathrm{cQED}$), space-averaged ($F_\textrm{total}$), and space-dependent ($F_\textrm{rad}$ at $\mathbf{r}_{opt}$) Purcell factors all reach values of $\sim 3$.

We need to remember that all the numerically calculated values and results above depend somewhat also on the chosen FDTD mesh size. To rule out the possibility that the observed trends are artifacts originating from the FDTD meshing, we calculate the Purcell factors using an analytical approach (see Appendix A for details) that does not involve meshing. The analytical $\Lambda$- and $f$-dependent profiles (blue dashed curves) are in good qualitative agreement with our FDTD results, as can be seen in Fig.~\ref{fig7_purcell}.
\section{Comparison with metal}
Although the unique property of our OMS is the self-enhancement of its own emission, it can also be used as a conventional \emph{surface} to enhance emission of external \emph{emitters}. In this regard, it behaves similarly to traditional plasmonic or inorganic-dielectric substrate. Actually, as shown in Fig.~\ref{fig5_nf}(a), the NFIE in our optimal OMS is much stronger outside the nanodisk than inside it. Consequently, placing an external emitter in the vicinity of the nanodisk at $\mathbf{r}=(54,0,74)$ and $(54,0,38)$ yields significantly higher $F_\textrm{rad}$ values of $\sim12.5$ and $\sim6.5$, respectively, at 592.5 nm. These values are four times higher than the $F_\textrm{rad}$ obtained at $\mathbf{r}=(48,0,74)$ and $(48,0,38)$, i.e., when the emitter is inside the nanodisk (see Table~\ref{table1_dipole} in Appendix C). Therefore, our OMS can be efficiently utilized to enhance emission from external emitters. This emitter can also be of the same material used in the OMS, yielding $F_\textrm{rad}>10$ when coated over the metasurface, for example, by pipetting.

In this context, it is worth comparing our OMS as a surface for SEF with its plasmonic counterpart. To do so, we designed and optimized a 2D square array of Au nanodisks featuring a PSLR peak at 592.5 nm, with $h=75$ nm, $d=50$ nm, $n_{1}=n_{2}=1.5$, and $\Lambda_{x}=\Lambda_{y}=\Lambda=390$ nm (see Fig.~\ref{fig9_au} in Appendix C). In this comparison, we also include the spectral position (573 nm) of the LSE/LSP peak alongside the PL/ESLR/PSLR peak at 592.5 nm. At both 573 nm and 592.5 nm, our optimal OMS provides $F_\textrm{rad}$ values comparable to (or even slightly better than) those of the Au array. Moreover, the OMS yields much higher $\eta_\textrm{rad}$ values and radiative-to-non-radiative ratios than the Au array, implying significantly lower material losses ($F_\textrm{nonrad}$) at both wavelengths (see Table~\ref{table2_au} in Appendix C). Therefore, even when acting solely as a surface for external emitters, our optimal OMS outperforms its plasmonic analog in SEF.
\section{Conclusion}
In this work, we have proposed an all-organic epsilon-negative optical metasurface that functions simultaneously as both the surface and the emitter in surface-enhanced fluorescence spectroscopy by self-enhancing its own photoluminescence emission. This replaces the common practice to use a plasmonic or inorganic-dielectric resonant surface to enhance the emission of an external emitter, such as organic molecules or quantum dots.

As the material for our organic metasurface, we utilized PVA heavily doped with TDBC yielding a collective oscillator strength of 0.3, so that it can act as an organic epsilon-negative material. We optimized the metasurface geometry as a square array of TDBC nanodisks with a lattice period of 390 nm, ensuring that the excitonic surface lattice resonance of the array perfectly overlaps with the TDBC emission spectrum at room temperature.

Our numerical finite-difference time-domain simulations under both plane-wave and dipole excitations, and complemented by analytical calculations, revealed that the above TDBC nanodisk array serves as the optimal all-organic metasurface in terms of field-enhancement, field-confinement, and emission enhancement. The reported emission parameters clearly demonstrated a novel self-enhancement effect with a Purcell factor of $\sim 3$.

Furthermore, when functioning exclusively as a resonant surface for external emitters, our optimal OMS outperforms its plasmonic counterpart by yielding similar or higher radiative Purcell factors while significantly reducing material losses in surface-enhanced fluorescence spectroscopy. These findings provide key insights into the development of all-organic, emissive, self-enhancing optical nanostructures.
\begin{acknowledgments}
We wish to acknowledge the Research Council of Finland for funding: A.D. and J.J.T. were funded by project 363656 (HARVEST), O.S. by 352727 (SUSMAT), and K.S.D. by 369819 (X-SHIELD).
\end{acknowledgments}
\section*{Data Availability}
The data that support the findings of this article are openly available \cite{dataset_2026}.
\appendix
\section{Analytical approach}
The total (radiative + non-radiative) Purcell factor is defined as the ratio of spontaneous emission rates in two different photonic environments, $F_\textrm{total}=\Gamma/\Gamma_0$. In particular, a dipole $\mathbf{d}$ at position $\mathbf{r}$ emits photons of frequency $\omega$ at the rate~\cite{Rybin_SR_2016}
\begin{equation}
    \Gamma=-\frac{2\omega^2}{\hbar\epsilon_0c^2}\mathrm{Im}\Big[\mathbf{d}^\dagger\overset{\leftrightarrow}{\mathbf{G}}(\mathbf{r},\mathbf{r},\omega)\mathbf{d}\Big].
\end{equation}
Here, $\overset{\leftrightarrow}{\mathbf{G}}(\mathbf{r},\mathbf{r}',\omega)$ is the dyadic Green's function at $\mathbf{r}$, when the light source is at $\mathbf{r}'$, $\hbar$ is the reduced Planck's constant, $\epsilon_0$ is the vacuum permittivity, and $c$ is the speed of light in vacuum. The rate can also be written in terms of the local electric field $\mathbf{E}_\text{loc}$ as~\cite{Novotny_nano_2025}
\begin{equation}
    \Gamma=-\frac{2}{\hbar\epsilon_0\mu_0c^2}\mathrm{Im}\big[\mathbf{d}^\dagger\mathbf{E}_\text{loc}\big],
\end{equation}
where $\mu_0$ is the vacuum permeability. Fixing the dipole source as a single excitonic nanoparticle, we may use the dipolar response relation $\mathbf{d}=\alpha\mathbf{E}_\text{loc}$, with $\alpha$ being the particle's polarizability~\cite{Kravets_CR_2018}. We thus obtain
\begin{equation}
    \Gamma=-\frac{2}{\hbar\epsilon_0\mu_0c^2}\mathrm{Im}\big[\alpha^*\mathbf{E}_\text{loc}^\dagger\mathbf{E}_\text{loc}\big]=\frac{2|\mathbf{E}_\text{loc}|^2}{\hbar\epsilon_0\mu_0c^2}\mathrm{Im}[\alpha].
\end{equation}
The Purcell factor for a single nanoparticle (SNP) then becomes
\begin{equation}
    F_\textrm{total}^\textrm{SNP}=\frac{2|\mathbf{E}_\text{loc}|^2}{\hbar\epsilon_0\mu_0c^2}\frac{\mathrm{Im}[\alpha^*]}{\Gamma_0}.
    \label{eq:FP-NP}
\end{equation}
$\Gamma_0$ is the spontaneous emission rate of a (regular) dipole in homogeneous reference medium.

Approximating the nanoparticle as a sphere of radius $r$, its polarizability can be written as~\cite{Humphrey_JO_2016}
\begin{equation}
    \alpha=\alpha_0\Bigg(1-\frac{ik^3}{6\pi}\alpha_0-\frac{k^2}{4\pi r}\alpha_0\Bigg)^{-1},
\end{equation}
where
\begin{equation}
    k=\frac{2\pi\sqrt{\epsilon_s}}{\lambda}
\end{equation}
is the wavenumber, and
\begin{equation}
    \alpha_0=4\pi r^3\frac{\epsilon-\epsilon_s}{\epsilon+2\epsilon_s}
\end{equation}
is the quasi-static polarizability. $\epsilon$ and $\epsilon_s$ are, respectively, the dielectric function of the nanoparticle and the relative permittivity of the surrounding medium. We model the dielectric function $\epsilon$ with Eq.~\eqref{Eq:lom} and set $r=50$ nm, $\epsilon_\infty=2.31$, $\epsilon_s=2.25$, $\lambda_0=587.6$ nm, $\lambda=592.5$ nm, and $\gamma=5.1$ meV.

If instead of a single nanoparticle we have a periodic square lattice of them, the polarizability of a single nanoparticle is modified by retarded dipole--dipole interactions with all other nanoparticles in the lattice, yielding the effective polarizability
\begin{equation}
    \alpha_\text{eff}=\frac{1}{1/\alpha-S}.
\end{equation}
Here, the so-called lattice sum $S$ is defined as
\begin{equation}
    S=\frac{1}{4\pi}\sum_je^{ikr_j}\Bigg[\frac{(1-ikr_j)(3\cos^2\theta_j-1)}{r_j^3}+\frac{k^2\sin^2\theta_j}{r_j}\Bigg],
\end{equation}
with $r_j=|\mathbf{r}_j|$ being the distance from the central nanoparticle $\mathbf{r}_0$ and $\theta_j$ the angle between $\mathbf{r}_j$ and $\mathbf{d}_0$.

As the new Purcell factor has otherwise the same form as previously in Eq.~\eqref{eq:FP-NP}, we get
\begin{equation}
F_\textrm{total}^\textrm{array}=\frac{\mathrm{Im}[\alpha_\text{eff}]}{\mathrm{Im}[\alpha]}F_\textrm{total}^\textrm{SNP},
\end{equation}
and in the case of randomly oriented dipoles and isotropic emission
\begin{equation}
F_\textrm{total}^\textrm{array}=\frac{\mathrm{Im}[\alpha_\text{eff}^x+\alpha_\text{eff}^y+\alpha_\text{eff}^z]}{3\mathrm{Im}[\alpha]}F_\textrm{total}^\textrm{SNP},
\label{eq:FP-array}
\end{equation}
where the superscripts $x$, $y$, and $z$ denote dipole orientations in the lattice sums. Finally, assuming identical radiative and non-radiative contributions for the array and SNP,
\begin{equation}
F_\textrm{rad}^\textrm{array}=\frac{\mathrm{Im}[\alpha_\text{eff}^x+\alpha_\text{eff}^y+\alpha_\text{eff}^z]}{3\mathrm{Im}[\alpha]}F_\textrm{rad}^\textrm{SNP}.
\label{eq:FP-array-rad}
\end{equation}

Fig.~\ref{fig7_purcell} shows the radiative Purcell factors predicted by both the FDTD and analytical approaches. In the analytical calculation, we consider a $301\times301$ lattice. To obtain $F_\text{rad}^\text{array}$, we multiply the analytically calculated ratio $\mathrm{Im}[\alpha_\text{eff}^x+\alpha_\text{eff}^y+\alpha_\text{eff}^z]/3\mathrm{Im}[\alpha]$ by the FDTD-calculated value $F_\text{rad}^\text{SNP}=0.3916$. The analytical approach treats the nanoparticles as dipoles and therefore cannot account for the positions of individual emitters within them, unlike the FDTD approach. Consequently, whereas the FDTD approach allows for spatial optimization of the emitters, the analytical approach accounts for this optimization by optimizing the emitter decay rate (5.1~meV rather than 46.1~meV). Clearly, the two methods are in good qualitative agreement. The few data points that Eq.~\eqref{eq:FP-array-rad} does not explain as well might be attributed to finite simulation time in FDTD or different nanoparticle shapes.
\section{Numerical approach}
The numerical simulations are performed using the finite-difference time-domain (FDTD) method \cite{Gedney_fdtd_2011} implemented in Ansys Lumerical FDTD solver \cite{Ansyslumerical_fdtd_2026,Ansys_fdtd_manual}. The extinction spectrum, near-field intensity ($|E|^2$), and mode volume ($V_m$) are computed under plane-wave excitation, while the radiative ($F_\textrm{rad}$) and non-radiative ($F_\textrm{nonrad}$) Purcell factors are obtained under dipole excitation.

In plane-wave simulations, a single nanodisk (unit cell) is excited by a broadband plane-wave source for normal incidence of light. Periodic boundaries with a period of $\Lambda_{x}=\Lambda_{y}=\Lambda$ (see Fig.~\ref{fig4_opt}(a)) are employed in the lateral in-plane ($x$ and $y$) dimensions and perfectly matched layers are used in the vertical out-of-plane ($z$) dimension. The geometrical parameters for the TDBC nanodisk are: height $h=75$ nm and diameter $d=100$ nm (see Fig.~\ref{fig4_opt}(a)). For the Au nanodisk, the geometrical parameters are given in Fig.~\ref{fig9_au}. The refractive indices of the substrate ($n_{1}$) and superstrate ($n_{2}$) are considered as $n_{1}=n_{2}=1.5$ to create an index-matched environment. The complex-dispersive permittivity of TDBC is modeled using Eq.~\eqref{Eq:lom} with parameters: $\epsilon_{\infty}=2.31$, $\gamma=46.1$ meV, and $E_{0}=2.11$ eV ($\sim588$ nm). Au permittivity is taken from the literature \cite{Johnson_PRB_1972}. The near-field intensity ($|E|^2$) and mode volume ($V_m$) are obtained using a frequency-domain field monitor and a modal volume analysis object monitor, respectively. The extinction spectrum is obtained as $\Lambda^{2}(1-T)$ \cite{Khlopin_JOSAB_2017}, where $T$ is the transmittance obtained using a frequency-domain power monitor \cite{Ansys_fdtd_manual}. 

In dipole simulations, a monochromatic point dipole source is excited at a position $\mathbf{r}=(x,y,z)$ inside a single nanodisk (unit cell) (see Fig.~\ref{fig6_ems}(a)). The boundary conditions, geometrical and material parameters of the nanodisks, and the index-matched environment are kept identical with the plane-wave simulations. The Purcell factors ($F_\textrm{rad}$ and $F_\textrm{nonrad}$) are obtained via a quantum efficiency analysis object monitor and the local field intensity ($|E|^{2}$) at the dipole location is obtained using a frequency-domain field monitor \cite{Ansys_fdtd_manual}. To mimic an incoherent unpolarized emission, for each $\mathbf{r}$, three simulations having the dipole source oriented along $x$, $y$, and $z$ directions are performed, and the results are averaged \cite{Hannes_OQE_2019,Ansys_dipole_2026}.

In both plane-wave and dipole simulations, the simulation region is discretized non-uniformly by using a fine local mesh ($\sim1-2$ nm) around the nanodisk and by coarsely discretizing elsewhere. $\Lambda$ is varied keeping $f=0.3$ and $f$ is varied keeping $\Lambda=390$ nm. The convergence tests are performed for non-uniform meshing to ensure numerical stability and accuracy during FDTD simulations.

In the mesh convergence study, dipole simulations are performed and radiative Purcell factor $F_\textrm{rad}$ is computed for local mesh sizes of 1, 2, and 3 nm. The Purcell factor shows only $\sim3\%$ relative error between the 1 nm and 2 nm meshes and hence, nearly converges at 2 nm mesh resolution (see Fig.~\ref{fig8_conv}). Consequently, a 2 nm local mesh is selected for all simulations to ensure convergence while maintaining a reasonable trade-off between accuracy and computational cost. In addition, for accurate comparison, the FDTD parameters are kept identical for all simulations.
\section{Supplementary information}
\begin{figure}[htpb]
\centering
\includegraphics[width=\columnwidth]{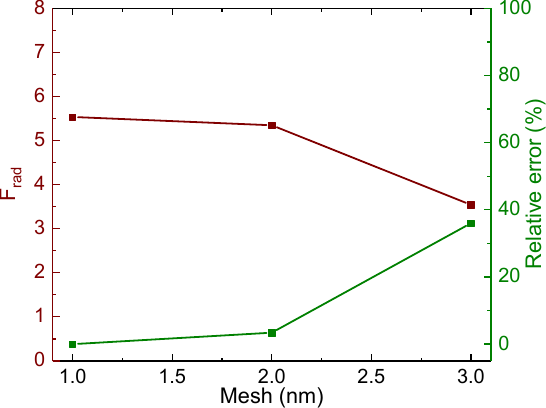}
\caption{Convergence test for FDTD mesh size. The radiative Purcell factor $F_\textrm{rad}$ is computed for local mesh sizes of 1, 2, and 3 nm. The Purcell factor shows only $\sim3\%$ relative error between the 1 nm and 2 nm meshes and hence, nearly converges at 2 nm mesh resolution.}
\label{fig8_conv}
\end{figure}

\begin{figure}[htpb]
\centering
\includegraphics[width=0.7\columnwidth]{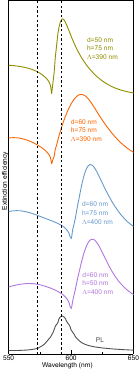}
\caption{Extinction spectra of a 2D square array of Au nanodisks (schematic shown in Fig.~\ref{fig4_opt}(a)) for $n_{1}=n_{2}=1.5$, normal incidence of $x$-polarized light, and different $h$, $d$, and $\Lambda_{x}=\Lambda_{y}=\Lambda$, along with the PL spectrum of TDBC. The black vertical dashed lines indicate the spectral positions of the LSE/LSP (573 nm) and PL/ESLR/PSLR (592.5 nm) peaks. The extinction efficiency means extinction cross-sections of an array normalized by the geometrical cross-section of a SND.}
\label{fig9_au}
\end{figure}

Supplementary figures (Figs.~\ref{fig8_conv} and \ref{fig9_au}) and tables (Tables~\ref{table1_dipole} and \ref{table2_au}) are reported here.
\begin{table}[htpb]
\caption{Emission properties of the optimal OMS.}
\label{table1_dipole}
\begin{ruledtabular}
\begin{tabular}{lr}
\multicolumn{2}{c}{Space-averaged values at 592.5 nm}\\
\hline
$F_\textrm{rad}$ & 1.49 \\
$F_\textrm{nonrad}$ & 1.55 \\
$F_\textrm{total}=F_\textrm{rad}+F_\textrm{nonrad}$ & 3.04 \\
$F_\mathrm{cQED}$ & 2.74 \\
$R/NR=F_\textrm{rad}/F_\textrm{nonrad}$ & 0.99 \\
$\eta_\textrm{rad}=F_\textrm{rad}/F_\textrm{total}$ & 0.49 \\
\hline
\multicolumn{2}{c}{$F_\textrm{total}$ values at 592.5 nm}\\
\hline
FDTD & 6.13 \\
Green function method & 6.13 \\
\hline
\multicolumn{2}{c}{$F_\textrm{rad}$ values at 592.5 nm}\\
\hline
2 dipoles at ($\pm48,0,74$) with $0^\circ$ phase difference & 3.33 \\
2 dipoles at ($\pm48,0,74$) with $180^\circ$ phase difference & 2.73 \\
1 dipole inside the nanodisk at ($48,0,74$) & 2.93 \\
1 dipole inside the nanodisk at ($48,0,38$) & 1.51 \\
1 dipole outside the nanodisk at ($54,0,74$) & 12.5 \\
1 dipole outside the nanodisk at ($54,0,38$) & 6.47 \\
\end{tabular}
\end{ruledtabular}
\end{table}
\begin{table}[b]
\caption{Comparison between emission properties of Au and TDBC 2D arrays at the LSE/LSP (573 nm) and PL/ESLR/PSLR (592.5 nm) peaks.}
\label{table2_au}
\begin{ruledtabular}
\begin{tabular}{ccc}
Parameters & 573 nm & 592.5 nm \\
\hline
\multicolumn{3}{c}{Dipole outside the Au nanodisk at ($30,0,37.5$)}\\
\hline
$F_\textrm{rad}$ & 1.87 & 6.15 \\
$\eta_\textrm{rad}$ & 0.02 & 0.04 \\
$R/NR$ & 0.02 & 0.04 \\
\hline
\multicolumn{3}{c}{Dipole outside the TDBC nanodisk at ($54,0,37.5$)}\\
\hline
$F_\textrm{rad}$ & 2.72 & 6.47 \\
$\eta_\textrm{rad}$ & 0.68 & 0.69 \\
$R/NR$ & 2.13 & 2.25 \\
\end{tabular}
\end{ruledtabular}
\end{table}
\FloatBarrier
\providecommand{\noopsort}[1]{}\providecommand{\singleletter}[1]{#1}%

\begin{thebibliography}{92}%
\makeatletter
\providecommand \@ifxundefined [1]{%
 \@ifx{#1\undefined}
}%
\providecommand \@ifnum [1]{%
 \ifnum #1\expandafter \@firstoftwo
 \else \expandafter \@secondoftwo
 \fi
}%
\providecommand \@ifx [1]{%
 \ifx #1\expandafter \@firstoftwo
 \else \expandafter \@secondoftwo
 \fi
}%
\providecommand \natexlab [1]{#1}%
\providecommand \enquote  [1]{``#1''}%
\providecommand \bibnamefont  [1]{#1}%
\providecommand \bibfnamefont [1]{#1}%
\providecommand \citenamefont [1]{#1}%
\providecommand \href@noop [0]{\@secondoftwo}%
\providecommand \href [0]{\begingroup \@sanitize@url \@href}%
\providecommand \@href[1]{\@@startlink{#1}\@@href}%
\providecommand \@@href[1]{\endgroup#1\@@endlink}%
\providecommand \@sanitize@url [0]{\catcode `\\12\catcode `\$12\catcode `\&12\catcode `\#12\catcode `\^12\catcode `\_12\catcode `\%12\relax}%
\providecommand \@@startlink[1]{}%
\providecommand \@@endlink[0]{}%
\providecommand \url  [0]{\begingroup\@sanitize@url \@url }%
\providecommand \@url [1]{\endgroup\@href {#1}{\urlprefix }}%
\providecommand \urlprefix  [0]{URL }%
\providecommand \Eprint [0]{\href }%
\providecommand \doibase [0]{https://doi.org/}%
\providecommand \selectlanguage [0]{\@gobble}%
\providecommand \bibinfo  [0]{\@secondoftwo}%
\providecommand \bibfield  [0]{\@secondoftwo}%
\providecommand \translation [1]{[#1]}%
\providecommand \BibitemOpen [0]{}%
\providecommand \bibitemStop [0]{}%
\providecommand \bibitemNoStop [0]{.\EOS\space}%
\providecommand \EOS [0]{\spacefactor3000\relax}%
\providecommand \BibitemShut  [1]{\csname bibitem#1\endcsname}%
\let\auto@bib@innerbib\@empty
\bibitem [{\citenamefont {Sun}\ \emph {et~al.}(2016)\citenamefont {Sun}, \citenamefont {Wu}, \citenamefont {Bai},\ and\ \citenamefont {Png}}]{Sun_PCCP_2016}%
  \BibitemOpen
  \bibfield  {author} {\bibinfo {author} {\bibfnamefont {S.}~\bibnamefont {Sun}}, \bibinfo {author} {\bibfnamefont {L.}~\bibnamefont {Wu}}, \bibinfo {author} {\bibfnamefont {P.}~\bibnamefont {Bai}},\ and\ \bibinfo {author} {\bibfnamefont {C.~E.}\ \bibnamefont {Png}},\ }\bibfield  {title} {\bibinfo {title} {Fluorescence enhancement in visible light: dielectric or noble metal?},\ }\href {https://doi.org/10.1039/c6cp03303b} {\bibfield  {journal} {\bibinfo  {journal} {Phys. Chem. Chem. Phys.}\ }\textbf {\bibinfo {volume} {18}},\ \bibinfo {pages} {19324} (\bibinfo {year} {2016})}\BibitemShut {NoStop}%
\bibitem [{\citenamefont {Bauch}\ \emph {et~al.}(2014)\citenamefont {Bauch}, \citenamefont {Toma}, \citenamefont {Toma}, \citenamefont {Zhang},\ and\ \citenamefont {Dostalek}}]{Bauch_Plas_2014}%
  \BibitemOpen
  \bibfield  {author} {\bibinfo {author} {\bibfnamefont {M.}~\bibnamefont {Bauch}}, \bibinfo {author} {\bibfnamefont {K.}~\bibnamefont {Toma}}, \bibinfo {author} {\bibfnamefont {M.}~\bibnamefont {Toma}}, \bibinfo {author} {\bibfnamefont {Q.}~\bibnamefont {Zhang}},\ and\ \bibinfo {author} {\bibfnamefont {J.}~\bibnamefont {Dostalek}},\ }\bibfield  {title} {\bibinfo {title} {Plasmon-enhanced fluorescence biosensors: a review},\ }\href {https://doi.org/10.1007/s11468-013-9660-5} {\bibfield  {journal} {\bibinfo  {journal} {Plasmonics}\ }\textbf {\bibinfo {volume} {9}},\ \bibinfo {pages} {781} (\bibinfo {year} {2014})}\BibitemShut {NoStop}%
\bibitem [{\citenamefont {Dasgupta}\ and\ \citenamefont {Ray}(2024)}]{Dasgupta_FC_2024}%
  \BibitemOpen
  \bibfield  {author} {\bibinfo {author} {\bibfnamefont {S.}~\bibnamefont {Dasgupta}}\ and\ \bibinfo {author} {\bibfnamefont {K.}~\bibnamefont {Ray}},\ }\bibfield  {title} {\bibinfo {title} {Plasmon-enhanced fluorescence for biophotonics and bio-analytical applications},\ }\href {https://doi.org/10.3389/fchem.2024.1407561} {\bibfield  {journal} {\bibinfo  {journal} {Front. Chem.}\ }\textbf {\bibinfo {volume} {12}},\ \bibinfo {pages} {1407561} (\bibinfo {year} {2024})}\BibitemShut {NoStop}%
\bibitem [{\citenamefont {Chen}\ \emph {et~al.}(2017)\citenamefont {Chen}, \citenamefont {Zhang}, \citenamefont {Qin}, \citenamefont {Gao}, \citenamefont {Xiao},\ and\ \citenamefont {Jia}}]{Chen_FP_2017}%
  \BibitemOpen
  \bibfield  {author} {\bibinfo {author} {\bibfnamefont {R.-Y.}\ \bibnamefont {Chen}}, \bibinfo {author} {\bibfnamefont {G.-F.}\ \bibnamefont {Zhang}}, \bibinfo {author} {\bibfnamefont {C.-B.}\ \bibnamefont {Qin}}, \bibinfo {author} {\bibfnamefont {Y.}~\bibnamefont {Gao}}, \bibinfo {author} {\bibfnamefont {L.-T.}\ \bibnamefont {Xiao}},\ and\ \bibinfo {author} {\bibfnamefont {S.-T.}\ \bibnamefont {Jia}},\ }\bibfield  {title} {\bibinfo {title} {Modification of single molecule fluorescence using external fields},\ }\href {https://doi.org/10.1007/s11467-016-0627-9} {\bibfield  {journal} {\bibinfo  {journal} {Front. Phys.}\ }\textbf {\bibinfo {volume} {12}},\ \bibinfo {pages} {128101} (\bibinfo {year} {2017})}\BibitemShut {NoStop}%
\bibitem [{\citenamefont {Minopoli}\ \emph {et~al.}(2022)\citenamefont {Minopoli}, \citenamefont {Acunzo}, \citenamefont {Della~Ventura},\ and\ \citenamefont {Velotta}}]{Minopoli_AMI_2022}%
  \BibitemOpen
  \bibfield  {author} {\bibinfo {author} {\bibfnamefont {A.}~\bibnamefont {Minopoli}}, \bibinfo {author} {\bibfnamefont {A.}~\bibnamefont {Acunzo}}, \bibinfo {author} {\bibfnamefont {B.}~\bibnamefont {Della~Ventura}},\ and\ \bibinfo {author} {\bibfnamefont {R.}~\bibnamefont {Velotta}},\ }\bibfield  {title} {\bibinfo {title} {Nanostructured surfaces as plasmonic biosensors: a review},\ }\href {https://doi.org/10.1002/admi.202101133} {\bibfield  {journal} {\bibinfo  {journal} {Adv. Mater. Interfaces}\ }\textbf {\bibinfo {volume} {9}},\ \bibinfo {pages} {2101133} (\bibinfo {year} {2022})}\BibitemShut {NoStop}%
\bibitem [{\citenamefont {Badshah}\ \emph {et~al.}(2020)\citenamefont {Badshah}, \citenamefont {Koh}, \citenamefont {Zia}, \citenamefont {Abbas}, \citenamefont {Zahra},\ and\ \citenamefont {Saleem}}]{Badshah_NM_2020}%
  \BibitemOpen
  \bibfield  {author} {\bibinfo {author} {\bibfnamefont {M.~A.}\ \bibnamefont {Badshah}}, \bibinfo {author} {\bibfnamefont {N.~Y.}\ \bibnamefont {Koh}}, \bibinfo {author} {\bibfnamefont {A.~W.}\ \bibnamefont {Zia}}, \bibinfo {author} {\bibfnamefont {N.}~\bibnamefont {Abbas}}, \bibinfo {author} {\bibfnamefont {Z.}~\bibnamefont {Zahra}},\ and\ \bibinfo {author} {\bibfnamefont {M.~W.}\ \bibnamefont {Saleem}},\ }\bibfield  {title} {\bibinfo {title} {Recent developments in plasmonic nanostructures for metal enhanced fluorescence-based biosensing},\ }\href {https://doi.org/10.3390/nano10091749} {\bibfield  {journal} {\bibinfo  {journal} {Nanomaterials}\ }\textbf {\bibinfo {volume} {10}},\ \bibinfo {pages} {1749} (\bibinfo {year} {2020})}\BibitemShut {NoStop}%
\bibitem [{\citenamefont {Guzatov}\ \emph {et~al.}(2012)\citenamefont {Guzatov}, \citenamefont {Vaschenko}, \citenamefont {Stankevich}, \citenamefont {Lunevich}, \citenamefont {Glukhov},\ and\ \citenamefont {Gaponenko}}]{Guzatov_JPCC_2012}%
  \BibitemOpen
  \bibfield  {author} {\bibinfo {author} {\bibfnamefont {D.~V.}\ \bibnamefont {Guzatov}}, \bibinfo {author} {\bibfnamefont {S.~V.}\ \bibnamefont {Vaschenko}}, \bibinfo {author} {\bibfnamefont {V.~V.}\ \bibnamefont {Stankevich}}, \bibinfo {author} {\bibfnamefont {A.~Y.}\ \bibnamefont {Lunevich}}, \bibinfo {author} {\bibfnamefont {Y.~F.}\ \bibnamefont {Glukhov}},\ and\ \bibinfo {author} {\bibfnamefont {S.~V.}\ \bibnamefont {Gaponenko}},\ }\bibfield  {title} {\bibinfo {title} {Plasmonic enhancement of molecular fluorescence near silver nanoparticles: theory, modeling, and experiment},\ }\href {https://doi.org/10.1021/jp301598w} {\bibfield  {journal} {\bibinfo  {journal} {J. Phys. Chem. C}\ }\textbf {\bibinfo {volume} {116}},\ \bibinfo {pages} {10723} (\bibinfo {year} {2012})}\BibitemShut {NoStop}%
\bibitem [{\citenamefont {Athanasiou}\ and\ \citenamefont {Martin}(2024)}]{Athanasiou_JPCC_2024}%
  \BibitemOpen
  \bibfield  {author} {\bibinfo {author} {\bibfnamefont {S.}~\bibnamefont {Athanasiou}}\ and\ \bibinfo {author} {\bibfnamefont {O.~J.~F.}\ \bibnamefont {Martin}},\ }\bibfield  {title} {\bibinfo {title} {Alternative plasmonic materials for fluorescence enhancement},\ }\href {https://doi.org/10.1021/acs.jpcc.4c05322} {\bibfield  {journal} {\bibinfo  {journal} {J. Phys. Chem. C}\ }\textbf {\bibinfo {volume} {128}},\ \bibinfo {pages} {18574} (\bibinfo {year} {2024})}\BibitemShut {NoStop}%
\bibitem [{\citenamefont {Perry}\ and\ \citenamefont {Scheuer}(2026)}]{Perry_OE_2026}%
  \BibitemOpen
  \bibfield  {author} {\bibinfo {author} {\bibfnamefont {T.}~\bibnamefont {Perry}}\ and\ \bibinfo {author} {\bibfnamefont {J.}~\bibnamefont {Scheuer}},\ }\bibfield  {title} {\bibinfo {title} {Enhancement and spectral reshaping of photo-luminescence from quantum wells using plasmonic metasurfaces},\ }\href {https://doi.org/https://doi.org/10.1364/OE.592893} {\bibfield  {journal} {\bibinfo  {journal} {Opt. Express}\ }\textbf {\bibinfo {volume} {34}},\ \bibinfo {pages} {17723} (\bibinfo {year} {2026})}\BibitemShut {NoStop}%
\bibitem [{\citenamefont {An{\u a}st{\u a}soaie}\ \emph {et~al.}(2026)\citenamefont {An{\u a}st{\u a}soaie}, \citenamefont {Mihalache}, \citenamefont {Brincoveanu}, \citenamefont {Dinescu}, \citenamefont {Kusko}, \citenamefont {Cristea},\ and\ \citenamefont {Tomescu}}]{Veronica_JEOSRP_2026}%
  \BibitemOpen
  \bibfield  {author} {\bibinfo {author} {\bibfnamefont {V.}~\bibnamefont {An{\u a}st{\u a}soaie}}, \bibinfo {author} {\bibfnamefont {I.}~\bibnamefont {Mihalache}}, \bibinfo {author} {\bibfnamefont {O.}~\bibnamefont {Brincoveanu}}, \bibinfo {author} {\bibfnamefont {A.}~\bibnamefont {Dinescu}}, \bibinfo {author} {\bibfnamefont {C.}~\bibnamefont {Kusko}}, \bibinfo {author} {\bibfnamefont {D.}~\bibnamefont {Cristea}},\ and\ \bibinfo {author} {\bibfnamefont {R.}~\bibnamefont {Tomescu}},\ }\bibfield  {title} {\bibinfo {title} {Enhancing fluorescence of low quantum yield fluorophores with plasmonic metasurfaces},\ }\href {https://doi.org/10.1051/jeos/2026022} {\bibfield  {journal} {\bibinfo  {journal} {J. Eur. Opt. Soc. Rapid Publ.}\ }\textbf {\bibinfo {volume} {22}},\ \bibinfo {pages} {28} (\bibinfo {year} {2026})}\BibitemShut {NoStop}%
\bibitem [{\citenamefont {An{\u a}st{\u a}soaie}\ \emph {et~al.}(2022)\citenamefont {An{\u a}st{\u a}soaie}, \citenamefont {Tomescu}, \citenamefont {Kusko}, \citenamefont {Mihalache}, \citenamefont {Dinescu}, \citenamefont {Parvulescu}, \citenamefont {Craciun}, \citenamefont {Caramizoiu},\ and\ \citenamefont {Cristea}}]{Veronica_Mat_2022}%
  \BibitemOpen
  \bibfield  {author} {\bibinfo {author} {\bibfnamefont {V.}~\bibnamefont {An{\u a}st{\u a}soaie}}, \bibinfo {author} {\bibfnamefont {R.}~\bibnamefont {Tomescu}}, \bibinfo {author} {\bibfnamefont {C.}~\bibnamefont {Kusko}}, \bibinfo {author} {\bibfnamefont {I.}~\bibnamefont {Mihalache}}, \bibinfo {author} {\bibfnamefont {A.}~\bibnamefont {Dinescu}}, \bibinfo {author} {\bibfnamefont {C.}~\bibnamefont {Parvulescu}}, \bibinfo {author} {\bibfnamefont {G.}~\bibnamefont {Craciun}}, \bibinfo {author} {\bibfnamefont {S.}~\bibnamefont {Caramizoiu}},\ and\ \bibinfo {author} {\bibfnamefont {D.}~\bibnamefont {Cristea}},\ }\bibfield  {title} {\bibinfo {title} {Influence of random plasmonic metasurfaces on fluorescence enhancement},\ }\href {https://doi.org/10.3390/ma15041429} {\bibfield  {journal} {\bibinfo  {journal} {Materials}\ }\textbf {\bibinfo {volume} {15}},\ \bibinfo {pages} {1429} (\bibinfo {year} {2022})}\BibitemShut {NoStop}%
\bibitem [{\citenamefont {Ece}\ \emph {et~al.}(2025)\citenamefont {Ece}, \citenamefont {Aslan}, \citenamefont {Hac{\i}osmano{\u g}lu},\ and\ \citenamefont {Inci}}]{Ece_AS_2025}%
  \BibitemOpen
  \bibfield  {author} {\bibinfo {author} {\bibfnamefont {E.}~\bibnamefont {Ece}}, \bibinfo {author} {\bibfnamefont {Y.}~\bibnamefont {Aslan}}, \bibinfo {author} {\bibfnamefont {N.}~\bibnamefont {Hac{\i}osmano{\u g}lu}},\ and\ \bibinfo {author} {\bibfnamefont {F.}~\bibnamefont {Inci}},\ }\bibfield  {title} {\bibinfo {title} {{MicroMetaSense}: coupling plasmonic metasurfaces with fluorescence for enhanced detection of microplastics in real samples},\ }\href {https://doi.org/10.1021/acssensors.4c02070} {\bibfield  {journal} {\bibinfo  {journal} {ACS Sens.}\ }\textbf {\bibinfo {volume} {10}},\ \bibinfo {pages} {725} (\bibinfo {year} {2025})}\BibitemShut {NoStop}%
\bibitem [{\citenamefont {Krasnok}\ \emph {et~al.}(2018)\citenamefont {Krasnok}, \citenamefont {Caldarola}, \citenamefont {Bonod},\ and\ \citenamefont {Al{\'u}}}]{Krasnok_AOM_2018}%
  \BibitemOpen
  \bibfield  {author} {\bibinfo {author} {\bibfnamefont {A.}~\bibnamefont {Krasnok}}, \bibinfo {author} {\bibfnamefont {M.}~\bibnamefont {Caldarola}}, \bibinfo {author} {\bibfnamefont {N.}~\bibnamefont {Bonod}},\ and\ \bibinfo {author} {\bibfnamefont {A.}~\bibnamefont {Al{\'u}}},\ }\bibfield  {title} {\bibinfo {title} {Spectroscopy and biosensing with optically resonant dielectric nanostructures},\ }\href {https://doi.org/10.1002/adom.201701094} {\bibfield  {journal} {\bibinfo  {journal} {Adv. Opt. Mater.}\ }\textbf {\bibinfo {volume} {6}},\ \bibinfo {pages} {1701094} (\bibinfo {year} {2018})}\BibitemShut {NoStop}%
\bibitem [{\citenamefont {Alhalaby}\ \emph {et~al.}(2021)\citenamefont {Alhalaby}, \citenamefont {Zaraket},\ and\ \citenamefont {Principe}}]{Alhalaby_RiO_2021}%
  \BibitemOpen
  \bibfield  {author} {\bibinfo {author} {\bibfnamefont {H.}~\bibnamefont {Alhalaby}}, \bibinfo {author} {\bibfnamefont {H.}~\bibnamefont {Zaraket}},\ and\ \bibinfo {author} {\bibfnamefont {M.}~\bibnamefont {Principe}},\ }\bibfield  {title} {\bibinfo {title} {Enhanced photoluminescence with dielectric nanostructures: a review},\ }\href {https://doi.org/10.1016/j.rio.2021.100073} {\bibfield  {journal} {\bibinfo  {journal} {Results in Optics}\ }\textbf {\bibinfo {volume} {3}},\ \bibinfo {pages} {100073} (\bibinfo {year} {2021})}\BibitemShut {NoStop}%
\bibitem [{\citenamefont {Regmi}\ \emph {et~al.}(2016)\citenamefont {Regmi}, \citenamefont {Berthelot}, \citenamefont {Winkler}, \citenamefont {Mivelle}, \citenamefont {Proust}, \citenamefont {Bedu}, \citenamefont {Ozerov}, \citenamefont {Begou}, \citenamefont {Lumeau}, \citenamefont {Rigneault}, \citenamefont {Garc{\'\i}a-Paraj{\'o}}, \citenamefont {Bidault}, \citenamefont {Wenger},\ and\ \citenamefont {Bonod}}]{Regmi_NL_2016}%
  \BibitemOpen
  \bibfield  {author} {\bibinfo {author} {\bibfnamefont {R.}~\bibnamefont {Regmi}}, \bibinfo {author} {\bibfnamefont {J.}~\bibnamefont {Berthelot}}, \bibinfo {author} {\bibfnamefont {P.~M.}\ \bibnamefont {Winkler}}, \bibinfo {author} {\bibfnamefont {M.}~\bibnamefont {Mivelle}}, \bibinfo {author} {\bibfnamefont {J.}~\bibnamefont {Proust}}, \bibinfo {author} {\bibfnamefont {F.}~\bibnamefont {Bedu}}, \bibinfo {author} {\bibfnamefont {I.}~\bibnamefont {Ozerov}}, \bibinfo {author} {\bibfnamefont {T.}~\bibnamefont {Begou}}, \bibinfo {author} {\bibfnamefont {J.}~\bibnamefont {Lumeau}}, \bibinfo {author} {\bibfnamefont {H.}~\bibnamefont {Rigneault}}, \bibinfo {author} {\bibfnamefont {M.~F.}\ \bibnamefont {Garc{\'\i}a-Paraj{\'o}}}, \bibinfo {author} {\bibfnamefont {S.}~\bibnamefont {Bidault}}, \bibinfo {author} {\bibfnamefont {J.}~\bibnamefont {Wenger}},\ and\ \bibinfo {author} {\bibfnamefont {N.}~\bibnamefont {Bonod}},\ }\bibfield  {title} {\bibinfo {title} {All-dielectric silicon nanogap antennas to enhance the
  fluorescence of single molecules},\ }\href {https://doi.org/10.1021/acs.nanolett.6b02076} {\bibfield  {journal} {\bibinfo  {journal} {Nano Lett.}\ }\textbf {\bibinfo {volume} {16}},\ \bibinfo {pages} {5143} (\bibinfo {year} {2016})}\BibitemShut {NoStop}%
\bibitem [{\citenamefont {Romano}\ \emph {et~al.}(2018)\citenamefont {Romano}, \citenamefont {Zito}, \citenamefont {Manag{\`o}}, \citenamefont {Calafiore}, \citenamefont {Penzo}, \citenamefont {Cabrini}, \citenamefont {De~Luca},\ and\ \citenamefont {Mocella}}]{Romano_JPCC_2018}%
  \BibitemOpen
  \bibfield  {author} {\bibinfo {author} {\bibfnamefont {S.}~\bibnamefont {Romano}}, \bibinfo {author} {\bibfnamefont {G.}~\bibnamefont {Zito}}, \bibinfo {author} {\bibfnamefont {S.}~\bibnamefont {Manag{\`o}}}, \bibinfo {author} {\bibfnamefont {G.}~\bibnamefont {Calafiore}}, \bibinfo {author} {\bibfnamefont {E.}~\bibnamefont {Penzo}}, \bibinfo {author} {\bibfnamefont {S.}~\bibnamefont {Cabrini}}, \bibinfo {author} {\bibfnamefont {A.~C.}\ \bibnamefont {De~Luca}},\ and\ \bibinfo {author} {\bibfnamefont {V.}~\bibnamefont {Mocella}},\ }\bibfield  {title} {\bibinfo {title} {Surface-enhanced {R}aman and fluorescence spectroscopy with an all-dielectric metasurface},\ }\href {https://doi.org/10.1021/acs.jpcc.8b03190} {\bibfield  {journal} {\bibinfo  {journal} {J. Phys. Chem. C}\ }\textbf {\bibinfo {volume} {122}},\ \bibinfo {pages} {19738} (\bibinfo {year} {2018})}\BibitemShut {NoStop}%
\bibitem [{\citenamefont {Luo}\ \emph {et~al.}(2026)\citenamefont {Luo}, \citenamefont {Yuan}, \citenamefont {Shi}, \citenamefont {Lin}, \citenamefont {Liu},\ and\ \citenamefont {Li}}]{Luo_CBI_2026}%
  \BibitemOpen
  \bibfield  {author} {\bibinfo {author} {\bibfnamefont {X.}~\bibnamefont {Luo}}, \bibinfo {author} {\bibfnamefont {Q.}~\bibnamefont {Yuan}}, \bibinfo {author} {\bibfnamefont {R.}~\bibnamefont {Shi}}, \bibinfo {author} {\bibfnamefont {S.}~\bibnamefont {Lin}}, \bibinfo {author} {\bibfnamefont {Y.}~\bibnamefont {Liu}},\ and\ \bibinfo {author} {\bibfnamefont {G.}~\bibnamefont {Li}},\ }\bibfield  {title} {\bibinfo {title} {All-dielectric metasurface-enhanced fluorescence for probing mitochondrial membrane potential dynamics},\ }\href {https://doi.org/https://doi.org/10.1021/cbmi.5c00123} {\bibfield  {journal} {\bibinfo  {journal} {Chem. Biomed. Imaging}\ }\textbf {\bibinfo {volume} {4}},\ \bibinfo {pages} {394} (\bibinfo {year} {2026})}\BibitemShut {NoStop}%
\bibitem [{\citenamefont {Iwanaga}(2020)}]{Iwanaga_AN_2020}%
  \BibitemOpen
  \bibfield  {author} {\bibinfo {author} {\bibfnamefont {M.}~\bibnamefont {Iwanaga}},\ }\bibfield  {title} {\bibinfo {title} {All-dielectric metasurface fluorescence biosensors for high-sensitivity antibody/antigen detection},\ }\href {https://doi.org/10.1021/acsnano.0c07722} {\bibfield  {journal} {\bibinfo  {journal} {ACS Nano}\ }\textbf {\bibinfo {volume} {14}},\ \bibinfo {pages} {17458} (\bibinfo {year} {2020})}\BibitemShut {NoStop}%
\bibitem [{\citenamefont {Lee}\ \emph {et~al.}(2019)\citenamefont {Lee}, \citenamefont {Yang}, \citenamefont {Yoon}, \citenamefont {Kim},\ and\ \citenamefont {Rho}}]{Lee_APL_2019}%
  \BibitemOpen
  \bibfield  {author} {\bibinfo {author} {\bibfnamefont {D.}~\bibnamefont {Lee}}, \bibinfo {author} {\bibfnamefont {Y.}~\bibnamefont {Yang}}, \bibinfo {author} {\bibfnamefont {G.}~\bibnamefont {Yoon}}, \bibinfo {author} {\bibfnamefont {M.}~\bibnamefont {Kim}},\ and\ \bibinfo {author} {\bibfnamefont {J.}~\bibnamefont {Rho}},\ }\bibfield  {title} {\bibinfo {title} {Resolution enhancement of fluorescence microscopy using encoded patterns from all-dielectric metasurfaces},\ }\href {https://doi.org/10.1063/1.5119006} {\bibfield  {journal} {\bibinfo  {journal} {Appl. Phys. Lett.}\ }\textbf {\bibinfo {volume} {115}},\ \bibinfo {pages} {101102} (\bibinfo {year} {2019})}\BibitemShut {NoStop}%
\bibitem [{\citenamefont {Lin}\ \emph {et~al.}(2022)\citenamefont {Lin}, \citenamefont {Hassanfiroozi}, \citenamefont {Jiang}, \citenamefont {Liao}, \citenamefont {Lee},\ and\ \citenamefont {Wu}}]{Lin_NP_2022}%
  \BibitemOpen
  \bibfield  {author} {\bibinfo {author} {\bibfnamefont {Y.-T.}\ \bibnamefont {Lin}}, \bibinfo {author} {\bibfnamefont {A.}~\bibnamefont {Hassanfiroozi}}, \bibinfo {author} {\bibfnamefont {W.-R.}\ \bibnamefont {Jiang}}, \bibinfo {author} {\bibfnamefont {M.-Y.}\ \bibnamefont {Liao}}, \bibinfo {author} {\bibfnamefont {W.-J.}\ \bibnamefont {Lee}},\ and\ \bibinfo {author} {\bibfnamefont {P.~C.}\ \bibnamefont {Wu}},\ }\bibfield  {title} {\bibinfo {title} {Photoluminescence enhancement with all-dielectric coherent metasurfaces},\ }\href {https://doi.org/10.1515/nanoph-2021-0640} {\bibfield  {journal} {\bibinfo  {journal} {Nanophotonics}\ }\textbf {\bibinfo {volume} {11}},\ \bibinfo {pages} {2701} (\bibinfo {year} {2022})}\BibitemShut {NoStop}%
\bibitem [{\citenamefont {Iwanaga}(2018)}]{Iwanaga_AS_2018}%
  \BibitemOpen
  \bibfield  {author} {\bibinfo {author} {\bibfnamefont {M.}~\bibnamefont {Iwanaga}},\ }\bibfield  {title} {\bibinfo {title} {All-dielectric metasurfaces with high-fluorescence-enhancing capability},\ }\href {https://doi.org/10.3390/app8081328} {\bibfield  {journal} {\bibinfo  {journal} {Appl. Sci.}\ }\textbf {\bibinfo {volume} {8}},\ \bibinfo {pages} {1328} (\bibinfo {year} {2018})}\BibitemShut {NoStop}%
\bibitem [{\citenamefont {Hu}\ \emph {et~al.}(2026)\citenamefont {Hu}, \citenamefont {Zhou}, \citenamefont {Dai}, \citenamefont {Luo}, \citenamefont {Liu}, \citenamefont {Guo}, \citenamefont {Qiu},\ and\ \citenamefont {Xu}}]{Hu_OME_2026}%
  \BibitemOpen
  \bibfield  {author} {\bibinfo {author} {\bibfnamefont {C.}~\bibnamefont {Hu}}, \bibinfo {author} {\bibfnamefont {Y.}~\bibnamefont {Zhou}}, \bibinfo {author} {\bibfnamefont {W.}~\bibnamefont {Dai}}, \bibinfo {author} {\bibfnamefont {C.}~\bibnamefont {Luo}}, \bibinfo {author} {\bibfnamefont {G.}~\bibnamefont {Liu}}, \bibinfo {author} {\bibfnamefont {Y.}~\bibnamefont {Guo}}, \bibinfo {author} {\bibfnamefont {F.}~\bibnamefont {Qiu}},\ and\ \bibinfo {author} {\bibfnamefont {X.}~\bibnamefont {Xu}},\ }\bibfield  {title} {\bibinfo {title} {Asymmetric dielectric metasurface for fluorescence enhancement of colloidal quantum dots at room temperature},\ }\href {https://doi.org/10.1364/OME.583976} {\bibfield  {journal} {\bibinfo  {journal} {Opt. Mater. Express}\ }\textbf {\bibinfo {volume} {16}},\ \bibinfo {pages} {1858} (\bibinfo {year} {2026})}\BibitemShut {NoStop}%
\bibitem [{\citenamefont {Cui}\ \emph {et~al.}(2018)\citenamefont {Cui}, \citenamefont {Zhou}, \citenamefont {Yuan}, \citenamefont {Qiu}, \citenamefont {Zhu}, \citenamefont {Wang}, \citenamefont {Li}, \citenamefont {Song}, \citenamefont {Huang}, \citenamefont {Wang}, \citenamefont {Zeng},\ and\ \citenamefont {Xia}}]{Cui_APh_2018}%
  \BibitemOpen
  \bibfield  {author} {\bibinfo {author} {\bibfnamefont {C.}~\bibnamefont {Cui}}, \bibinfo {author} {\bibfnamefont {C.}~\bibnamefont {Zhou}}, \bibinfo {author} {\bibfnamefont {S.}~\bibnamefont {Yuan}}, \bibinfo {author} {\bibfnamefont {X.}~\bibnamefont {Qiu}}, \bibinfo {author} {\bibfnamefont {L.}~\bibnamefont {Zhu}}, \bibinfo {author} {\bibfnamefont {Y.}~\bibnamefont {Wang}}, \bibinfo {author} {\bibfnamefont {Y.}~\bibnamefont {Li}}, \bibinfo {author} {\bibfnamefont {J.}~\bibnamefont {Song}}, \bibinfo {author} {\bibfnamefont {Q.}~\bibnamefont {Huang}}, \bibinfo {author} {\bibfnamefont {Y.}~\bibnamefont {Wang}}, \bibinfo {author} {\bibfnamefont {C.}~\bibnamefont {Zeng}},\ and\ \bibinfo {author} {\bibfnamefont {J.}~\bibnamefont {Xia}},\ }\bibfield  {title} {\bibinfo {title} {Multiple {F}ano resonances in symmetry-breaking silicon metasurface for manipulating light emission},\ }\href {https://doi.org/10.1021/acsphotonics.8b00754} {\bibfield  {journal} {\bibinfo  {journal} {ACS Photonics}\ }\textbf {\bibinfo
  {volume} {5}},\ \bibinfo {pages} {4074} (\bibinfo {year} {2018})}\BibitemShut {NoStop}%
\bibitem [{\citenamefont {Yuan}\ \emph {et~al.}(2017)\citenamefont {Yuan}, \citenamefont {Qiu}, \citenamefont {Cui}, \citenamefont {Zhu}, \citenamefont {Wang}, \citenamefont {Li}, \citenamefont {Song}, \citenamefont {Huang},\ and\ \citenamefont {Xia}}]{Yuan_AN_2017}%
  \BibitemOpen
  \bibfield  {author} {\bibinfo {author} {\bibfnamefont {S.}~\bibnamefont {Yuan}}, \bibinfo {author} {\bibfnamefont {X.}~\bibnamefont {Qiu}}, \bibinfo {author} {\bibfnamefont {C.}~\bibnamefont {Cui}}, \bibinfo {author} {\bibfnamefont {L.}~\bibnamefont {Zhu}}, \bibinfo {author} {\bibfnamefont {Y.}~\bibnamefont {Wang}}, \bibinfo {author} {\bibfnamefont {Y.}~\bibnamefont {Li}}, \bibinfo {author} {\bibfnamefont {J.}~\bibnamefont {Song}}, \bibinfo {author} {\bibfnamefont {Q.}~\bibnamefont {Huang}},\ and\ \bibinfo {author} {\bibfnamefont {J.}~\bibnamefont {Xia}},\ }\bibfield  {title} {\bibinfo {title} {Strong photoluminescence enhancement in all-dielectric {F}ano metasurface with high quality factor},\ }\href {https://doi.org/10.1021/acsnano.7b04810} {\bibfield  {journal} {\bibinfo  {journal} {ACS Nano}\ }\textbf {\bibinfo {volume} {11}},\ \bibinfo {pages} {10704} (\bibinfo {year} {2017})}\BibitemShut {NoStop}%
\bibitem [{\citenamefont {Liu}\ \emph {et~al.}(2018)\citenamefont {Liu}, \citenamefont {Vaskin}, \citenamefont {Addamane}, \citenamefont {Leung}, \citenamefont {Tsai}, \citenamefont {Yang}, \citenamefont {Vabishchevich}, \citenamefont {Keeler}, \citenamefont {Wang}, \citenamefont {He}, \citenamefont {Kim}, \citenamefont {Hartmann}, \citenamefont {Htoon}, \citenamefont {Doorn}, \citenamefont {Zilk}, \citenamefont {Pertsch}, \citenamefont {Balakrishnan}, \citenamefont {Sinclair}, \citenamefont {Staude},\ and\ \citenamefont {Brener}}]{Liu_NL_2018}%
  \BibitemOpen
  \bibfield  {author} {\bibinfo {author} {\bibfnamefont {S.}~\bibnamefont {Liu}}, \bibinfo {author} {\bibfnamefont {A.}~\bibnamefont {Vaskin}}, \bibinfo {author} {\bibfnamefont {S.}~\bibnamefont {Addamane}}, \bibinfo {author} {\bibfnamefont {B.}~\bibnamefont {Leung}}, \bibinfo {author} {\bibfnamefont {M.-C.}\ \bibnamefont {Tsai}}, \bibinfo {author} {\bibfnamefont {Y.}~\bibnamefont {Yang}}, \bibinfo {author} {\bibfnamefont {P.~P.}\ \bibnamefont {Vabishchevich}}, \bibinfo {author} {\bibfnamefont {G.~A.}\ \bibnamefont {Keeler}}, \bibinfo {author} {\bibfnamefont {G.}~\bibnamefont {Wang}}, \bibinfo {author} {\bibfnamefont {X.}~\bibnamefont {He}}, \bibinfo {author} {\bibfnamefont {Y.}~\bibnamefont {Kim}}, \bibinfo {author} {\bibfnamefont {N.~F.}\ \bibnamefont {Hartmann}}, \bibinfo {author} {\bibfnamefont {H.}~\bibnamefont {Htoon}}, \bibinfo {author} {\bibfnamefont {S.~K.}\ \bibnamefont {Doorn}}, \bibinfo {author} {\bibfnamefont {M.}~\bibnamefont {Zilk}}, \bibinfo {author} {\bibfnamefont {T.}~\bibnamefont
  {Pertsch}}, \bibinfo {author} {\bibfnamefont {G.}~\bibnamefont {Balakrishnan}}, \bibinfo {author} {\bibfnamefont {M.~B.}\ \bibnamefont {Sinclair}}, \bibinfo {author} {\bibfnamefont {I.}~\bibnamefont {Staude}},\ and\ \bibinfo {author} {\bibfnamefont {I.}~\bibnamefont {Brener}},\ }\bibfield  {title} {\bibinfo {title} {Light-emitting metasurfaces: simultaneous control of spontaneous emission and far-field radiation},\ }\href {https://doi.org/10.1021/acs.nanolett.8b02808} {\bibfield  {journal} {\bibinfo  {journal} {Nano Lett.}\ }\textbf {\bibinfo {volume} {18}},\ \bibinfo {pages} {6906} (\bibinfo {year} {2018})}\BibitemShut {NoStop}%
\bibitem [{\citenamefont {Marangi}\ \emph {et~al.}(2024)\citenamefont {Marangi}, \citenamefont {Wang}, \citenamefont {Wu}, \citenamefont {Tjiptoharsono}, \citenamefont {Kuznetsov}, \citenamefont {Adamo},\ and\ \citenamefont {Soci}}]{Marangi_NP_2024}%
  \BibitemOpen
  \bibfield  {author} {\bibinfo {author} {\bibfnamefont {M.}~\bibnamefont {Marangi}}, \bibinfo {author} {\bibfnamefont {Y.}~\bibnamefont {Wang}}, \bibinfo {author} {\bibfnamefont {M.}~\bibnamefont {Wu}}, \bibinfo {author} {\bibfnamefont {F.}~\bibnamefont {Tjiptoharsono}}, \bibinfo {author} {\bibfnamefont {A.~I.}\ \bibnamefont {Kuznetsov}}, \bibinfo {author} {\bibfnamefont {G.}~\bibnamefont {Adamo}},\ and\ \bibinfo {author} {\bibfnamefont {C.}~\bibnamefont {Soci}},\ }\bibfield  {title} {\bibinfo {title} {Enhancing cooperativity of molecular {J}-aggregates by resonantly coupled dielectric metasurfaces},\ }\href {https://doi.org/10.1515/nanoph-2024-0117} {\bibfield  {journal} {\bibinfo  {journal} {Nanophotonics}\ }\textbf {\bibinfo {volume} {13}},\ \bibinfo {pages} {3519} (\bibinfo {year} {2024})}\BibitemShut {NoStop}%
\bibitem [{\citenamefont {Yang}\ \emph {et~al.}(2017)\citenamefont {Yang}, \citenamefont {Miller}, \citenamefont {Christensen}, \citenamefont {Joannopoulos},\ and\ \citenamefont {Solja{\v c}i{\'c}}}]{Yang_NL_2017}%
  \BibitemOpen
  \bibfield  {author} {\bibinfo {author} {\bibfnamefont {Y.}~\bibnamefont {Yang}}, \bibinfo {author} {\bibfnamefont {O.~D.}\ \bibnamefont {Miller}}, \bibinfo {author} {\bibfnamefont {T.}~\bibnamefont {Christensen}}, \bibinfo {author} {\bibfnamefont {J.~D.}\ \bibnamefont {Joannopoulos}},\ and\ \bibinfo {author} {\bibfnamefont {M.}~\bibnamefont {Solja{\v c}i{\'c}}},\ }\bibfield  {title} {\bibinfo {title} {Low-loss plasmonic dielectric nanoresonators},\ }\href {https://doi.org/10.1021/acs.nanolett.7b00852} {\bibfield  {journal} {\bibinfo  {journal} {Nano Lett.}\ }\textbf {\bibinfo {volume} {17}},\ \bibinfo {pages} {3238} (\bibinfo {year} {2017})}\BibitemShut {NoStop}%
\bibitem [{\citenamefont {Iwanaga}\ \emph {et~al.}(2025)\citenamefont {Iwanaga}, \citenamefont {Hu},\ and\ \citenamefont {Tang}}]{Iwanaga_APR_2025}%
  \BibitemOpen
  \bibfield  {author} {\bibinfo {author} {\bibfnamefont {M.}~\bibnamefont {Iwanaga}}, \bibinfo {author} {\bibfnamefont {Q.}~\bibnamefont {Hu}},\ and\ \bibinfo {author} {\bibfnamefont {Y.}~\bibnamefont {Tang}},\ }\bibfield  {title} {\bibinfo {title} {Metasurface biosensors: status and prospects},\ }\href {https://doi.org/10.1063/5.0253333} {\bibfield  {journal} {\bibinfo  {journal} {Appl. Phys. Rev.}\ }\textbf {\bibinfo {volume} {12}},\ \bibinfo {pages} {021305} (\bibinfo {year} {2025})}\BibitemShut {NoStop}%
\bibitem [{\citenamefont {Garc{\'\i}a~Garc{\'\i}a}\ \emph {et~al.}(2025)\citenamefont {Garc{\'\i}a~Garc{\'\i}a}, \citenamefont {Fern{\'a}ndez-Manteca}, \citenamefont {Zografopoulos}, \citenamefont {G{\'o}mez-Gald{\'o}s}, \citenamefont {Ocampo-Sosa}, \citenamefont {Rodr{\'\i}guez-Cobo}, \citenamefont {Algorri},\ and\ \citenamefont {Cobo}}]{Borja_BS_2025}%
  \BibitemOpen
  \bibfield  {author} {\bibinfo {author} {\bibfnamefont {B.}~\bibnamefont {Garc{\'\i}a~Garc{\'\i}a}}, \bibinfo {author} {\bibfnamefont {M.~G.}\ \bibnamefont {Fern{\'a}ndez-Manteca}}, \bibinfo {author} {\bibfnamefont {D.~C.}\ \bibnamefont {Zografopoulos}}, \bibinfo {author} {\bibfnamefont {C.}~\bibnamefont {G{\'o}mez-Gald{\'o}s}}, \bibinfo {author} {\bibfnamefont {A.~A.}\ \bibnamefont {Ocampo-Sosa}}, \bibinfo {author} {\bibfnamefont {L.}~\bibnamefont {Rodr{\'\i}guez-Cobo}}, \bibinfo {author} {\bibfnamefont {J.~F.}\ \bibnamefont {Algorri}},\ and\ \bibinfo {author} {\bibfnamefont {A.}~\bibnamefont {Cobo}},\ }\bibfield  {title} {\bibinfo {title} {Plasmonic and dielectric metasurfaces for enhanced spectroscopic techniques},\ }\href {https://doi.org/10.3390/bios15070401} {\bibfield  {journal} {\bibinfo  {journal} {Biosensors}\ }\textbf {\bibinfo {volume} {15}},\ \bibinfo {pages} {401} (\bibinfo {year} {2025})}\BibitemShut {NoStop}%
\bibitem [{\citenamefont {Chen}\ \emph {et~al.}(2022)\citenamefont {Chen}, \citenamefont {Chen}, \citenamefont {Cheng}, \citenamefont {Zhang}, \citenamefont {Cui},\ and\ \citenamefont {Ai}}]{Chen_CS_2022}%
  \BibitemOpen
  \bibfield  {author} {\bibinfo {author} {\bibfnamefont {P.}~\bibnamefont {Chen}}, \bibinfo {author} {\bibfnamefont {X.}~\bibnamefont {Chen}}, \bibinfo {author} {\bibfnamefont {M.}~\bibnamefont {Cheng}}, \bibinfo {author} {\bibfnamefont {C.}~\bibnamefont {Zhang}}, \bibinfo {author} {\bibfnamefont {J.}~\bibnamefont {Cui}},\ and\ \bibinfo {author} {\bibfnamefont {B.}~\bibnamefont {Ai}},\ }\bibfield  {title} {\bibinfo {title} {Plasmonic sensor and surface enhanced fluorescence imaging based on hollow nanocone arrays},\ }\href {https://doi.org/10.3390/chemosensors10100431} {\bibfield  {journal} {\bibinfo  {journal} {Chemosensors}\ }\textbf {\bibinfo {volume} {10}},\ \bibinfo {pages} {431} (\bibinfo {year} {2022})}\BibitemShut {NoStop}%
\bibitem [{\citenamefont {Laux}\ \emph {et~al.}(2017)\citenamefont {Laux}, \citenamefont {Bonod},\ and\ \citenamefont {G{\'e}rard}}]{Laux_JPCC_2017}%
  \BibitemOpen
  \bibfield  {author} {\bibinfo {author} {\bibfnamefont {F.}~\bibnamefont {Laux}}, \bibinfo {author} {\bibfnamefont {N.}~\bibnamefont {Bonod}},\ and\ \bibinfo {author} {\bibfnamefont {D.}~\bibnamefont {G{\'e}rard}},\ }\bibfield  {title} {\bibinfo {title} {Single emitter fluorescence enhancement with surface lattice resonances},\ }\href {https://doi.org/10.1021/acs.jpcc.7b04207} {\bibfield  {journal} {\bibinfo  {journal} {J. Phys. Chem. C}\ }\textbf {\bibinfo {volume} {121}},\ \bibinfo {pages} {13280} (\bibinfo {year} {2017})}\BibitemShut {NoStop}%
\bibitem [{\citenamefont {Vecchi}\ \emph {et~al.}(2009)\citenamefont {Vecchi}, \citenamefont {Giannini},\ and\ \citenamefont {G{\'o}mez~Rivas}}]{Vecchi_PRL_2009}%
  \BibitemOpen
  \bibfield  {author} {\bibinfo {author} {\bibfnamefont {G.}~\bibnamefont {Vecchi}}, \bibinfo {author} {\bibfnamefont {V.}~\bibnamefont {Giannini}},\ and\ \bibinfo {author} {\bibfnamefont {J.}~\bibnamefont {G{\'o}mez~Rivas}},\ }\bibfield  {title} {\bibinfo {title} {Shaping the fluorescent emission by lattice resonances in plasmonic crystals of nanoantennas},\ }\href {https://doi.org/10.1103/PhysRevLett.102.146807} {\bibfield  {journal} {\bibinfo  {journal} {Phys. Rev. Lett.}\ }\textbf {\bibinfo {volume} {102}},\ \bibinfo {pages} {146807} (\bibinfo {year} {2009})}\BibitemShut {NoStop}%
\bibitem [{\citenamefont {Liu}\ \emph {et~al.}(2017)\citenamefont {Liu}, \citenamefont {Zhu}, \citenamefont {Wu}, \citenamefont {Cheng}, \citenamefont {Gu}, \citenamefont {Xu}, \citenamefont {Chen}, \citenamefont {Liu}, \citenamefont {Chen},\ and\ \citenamefont {Ouyang}}]{Liu_APL_2017}%
  \BibitemOpen
  \bibfield  {author} {\bibinfo {author} {\bibfnamefont {B.}~\bibnamefont {Liu}}, \bibinfo {author} {\bibfnamefont {Z.}~\bibnamefont {Zhu}}, \bibinfo {author} {\bibfnamefont {Q.}~\bibnamefont {Wu}}, \bibinfo {author} {\bibfnamefont {C.}~\bibnamefont {Cheng}}, \bibinfo {author} {\bibfnamefont {M.}~\bibnamefont {Gu}}, \bibinfo {author} {\bibfnamefont {J.}~\bibnamefont {Xu}}, \bibinfo {author} {\bibfnamefont {H.}~\bibnamefont {Chen}}, \bibinfo {author} {\bibfnamefont {J.}~\bibnamefont {Liu}}, \bibinfo {author} {\bibfnamefont {L.}~\bibnamefont {Chen}},\ and\ \bibinfo {author} {\bibfnamefont {X.}~\bibnamefont {Ouyang}},\ }\bibfield  {title} {\bibinfo {title} {Plasmonic lattice resonance-enhanced light emission from plastic scintillators by periodical ag nanoparticle arrays},\ }\href {https://doi.org/10.1063/1.4982782} {\bibfield  {journal} {\bibinfo  {journal} {Appl. Phys. Lett.}\ }\textbf {\bibinfo {volume} {110}},\ \bibinfo {pages} {181905} (\bibinfo {year} {2017})}\BibitemShut {NoStop}%
\bibitem [{\citenamefont {Huang}\ \emph {et~al.}(2013)\citenamefont {Huang}, \citenamefont {Huang}, \citenamefont {Meng}, \citenamefont {Lakowicz},\ and\ \citenamefont {Fu}}]{Huang_CC_2013}%
  \BibitemOpen
  \bibfield  {author} {\bibinfo {author} {\bibfnamefont {Q.}~\bibnamefont {Huang}}, \bibinfo {author} {\bibfnamefont {Z.}~\bibnamefont {Huang}}, \bibinfo {author} {\bibfnamefont {G.}~\bibnamefont {Meng}}, \bibinfo {author} {\bibfnamefont {J.~R.}\ \bibnamefont {Lakowicz}},\ and\ \bibinfo {author} {\bibfnamefont {Y.}~\bibnamefont {Fu}},\ }\bibfield  {title} {\bibinfo {title} {Plasmonic nanorod arrays for enhancement of single-molecule detection},\ }\href {https://doi.org/10.1039/c3cc42629g} {\bibfield  {journal} {\bibinfo  {journal} {Chem. Commun.}\ }\textbf {\bibinfo {volume} {49}},\ \bibinfo {pages} {11743} (\bibinfo {year} {2013})}\BibitemShut {NoStop}%
\bibitem [{\citenamefont {Guo}\ \emph {et~al.}(2015)\citenamefont {Guo}, \citenamefont {Derom}, \citenamefont {V{\"a}kev{\"a}inen}, \citenamefont {van Dijk-Moes}, \citenamefont {Liljeroth}, \citenamefont {Vanmaekelbergh},\ and\ \citenamefont {T{\"o}rm{\"a}}}]{Guo_OE_2015}%
  \BibitemOpen
  \bibfield  {author} {\bibinfo {author} {\bibfnamefont {R.}~\bibnamefont {Guo}}, \bibinfo {author} {\bibfnamefont {S.}~\bibnamefont {Derom}}, \bibinfo {author} {\bibfnamefont {A.~I.}\ \bibnamefont {V{\"a}kev{\"a}inen}}, \bibinfo {author} {\bibfnamefont {R.~J.~A.}\ \bibnamefont {van Dijk-Moes}}, \bibinfo {author} {\bibfnamefont {P.}~\bibnamefont {Liljeroth}}, \bibinfo {author} {\bibfnamefont {D.}~\bibnamefont {Vanmaekelbergh}},\ and\ \bibinfo {author} {\bibfnamefont {P.}~\bibnamefont {T{\"o}rm{\"a}}},\ }\bibfield  {title} {\bibinfo {title} {Controlling quantum dot emission by plasmonic nanoarrays},\ }\href {https://doi.org/10.1364/OE.23.028206} {\bibfield  {journal} {\bibinfo  {journal} {Opt. Express}\ }\textbf {\bibinfo {volume} {23}},\ \bibinfo {pages} {28206} (\bibinfo {year} {2015})}\BibitemShut {NoStop}%
\bibitem [{\citenamefont {Hamans}\ \emph {et~al.}(2019)\citenamefont {Hamans}, \citenamefont {Parente}, \citenamefont {Castellanos}, \citenamefont {Ramezani}, \citenamefont {G{\'o}mez~Rivas},\ and\ \citenamefont {Baldi}}]{Hamans_AN_2019}%
  \BibitemOpen
  \bibfield  {author} {\bibinfo {author} {\bibfnamefont {R.~F.}\ \bibnamefont {Hamans}}, \bibinfo {author} {\bibfnamefont {M.}~\bibnamefont {Parente}}, \bibinfo {author} {\bibfnamefont {G.~W.}\ \bibnamefont {Castellanos}}, \bibinfo {author} {\bibfnamefont {M.}~\bibnamefont {Ramezani}}, \bibinfo {author} {\bibfnamefont {J.}~\bibnamefont {G{\'o}mez~Rivas}},\ and\ \bibinfo {author} {\bibfnamefont {A.}~\bibnamefont {Baldi}},\ }\bibfield  {title} {\bibinfo {title} {Super-resolution mapping of enhanced emission by collective plasmonic resonances},\ }\href {https://doi.org/10.1021/acsnano.9b00132} {\bibfield  {journal} {\bibinfo  {journal} {ACS Nano}\ }\textbf {\bibinfo {volume} {13}},\ \bibinfo {pages} {4514} (\bibinfo {year} {2019})}\BibitemShut {NoStop}%
\bibitem [{\citenamefont {Kamakura}\ \emph {et~al.}(2018)\citenamefont {Kamakura}, \citenamefont {Murai}, \citenamefont {Fujita},\ and\ \citenamefont {Tanaka}}]{Kamakura_APh_2018}%
  \BibitemOpen
  \bibfield  {author} {\bibinfo {author} {\bibfnamefont {R.}~\bibnamefont {Kamakura}}, \bibinfo {author} {\bibfnamefont {S.}~\bibnamefont {Murai}}, \bibinfo {author} {\bibfnamefont {K.}~\bibnamefont {Fujita}},\ and\ \bibinfo {author} {\bibfnamefont {K.}~\bibnamefont {Tanaka}},\ }\bibfield  {title} {\bibinfo {title} {Enhanced photoluminescence from organic dyes coupled to periodic array of zirconium nitride nanoparticles},\ }\href {https://doi.org/10.1021/acsphotonics.8b00320} {\bibfield  {journal} {\bibinfo  {journal} {ACS Photonics}\ }\textbf {\bibinfo {volume} {5}},\ \bibinfo {pages} {3057} (\bibinfo {year} {2018})}\BibitemShut {NoStop}%
\bibitem [{\citenamefont {Jha}\ \emph {et~al.}(2015)\citenamefont {Jha}, \citenamefont {Mojarad}, \citenamefont {Agio}, \citenamefont {L{\"o}ffler},\ and\ \citenamefont {Ekinci}}]{Jha_OE_2015}%
  \BibitemOpen
  \bibfield  {author} {\bibinfo {author} {\bibfnamefont {S.~K.}\ \bibnamefont {Jha}}, \bibinfo {author} {\bibfnamefont {N.}~\bibnamefont {Mojarad}}, \bibinfo {author} {\bibfnamefont {M.}~\bibnamefont {Agio}}, \bibinfo {author} {\bibfnamefont {J.~F.}\ \bibnamefont {L{\"o}ffler}},\ and\ \bibinfo {author} {\bibfnamefont {Y.}~\bibnamefont {Ekinci}},\ }\bibfield  {title} {\bibinfo {title} {Enhancement of the intrinsic fluorescence of adenine using aluminum nanoparticle arrays},\ }\href {https://doi.org/10.1364/OE.23.024719} {\bibfield  {journal} {\bibinfo  {journal} {Opt. Express}\ }\textbf {\bibinfo {volume} {23}},\ \bibinfo {pages} {24719} (\bibinfo {year} {2015})}\BibitemShut {NoStop}%
\bibitem [{\citenamefont {Sergeeva}\ \emph {et~al.}(2023)\citenamefont {Sergeeva}, \citenamefont {Pavlov}, \citenamefont {Seredin}, \citenamefont {Mitsai}, \citenamefont {Sergeev}, \citenamefont {Modin}, \citenamefont {Sokolova}, \citenamefont {Lau}, \citenamefont {Baryshnikova}, \citenamefont {Petrov}, \citenamefont {Kershaw}, \citenamefont {Kuchmizhak}, \citenamefont {Wong},\ and\ \citenamefont {Rogach}}]{Sergeeva_AFM_2023}%
  \BibitemOpen
  \bibfield  {author} {\bibinfo {author} {\bibfnamefont {K.~A.}\ \bibnamefont {Sergeeva}}, \bibinfo {author} {\bibfnamefont {D.~V.}\ \bibnamefont {Pavlov}}, \bibinfo {author} {\bibfnamefont {A.~A.}\ \bibnamefont {Seredin}}, \bibinfo {author} {\bibfnamefont {E.~V.}\ \bibnamefont {Mitsai}}, \bibinfo {author} {\bibfnamefont {A.~A.}\ \bibnamefont {Sergeev}}, \bibinfo {author} {\bibfnamefont {E.~B.}\ \bibnamefont {Modin}}, \bibinfo {author} {\bibfnamefont {A.~V.}\ \bibnamefont {Sokolova}}, \bibinfo {author} {\bibfnamefont {T.~C.}\ \bibnamefont {Lau}}, \bibinfo {author} {\bibfnamefont {K.~V.}\ \bibnamefont {Baryshnikova}}, \bibinfo {author} {\bibfnamefont {M.~I.}\ \bibnamefont {Petrov}}, \bibinfo {author} {\bibfnamefont {S.~V.}\ \bibnamefont {Kershaw}}, \bibinfo {author} {\bibfnamefont {A.~A.}\ \bibnamefont {Kuchmizhak}}, \bibinfo {author} {\bibfnamefont {K.~S.}\ \bibnamefont {Wong}},\ and\ \bibinfo {author} {\bibfnamefont {A.~L.}\ \bibnamefont {Rogach}},\ }\bibfield  {title} {\bibinfo {title} {Laser‐printed
  plasmonic metasurface supporting bound states in the continuum enhances and shapes infrared spontaneous emission of coupled {HgTe} quantum dots},\ }\href {https://doi.org/10.1002/adfm.202307660} {\bibfield  {journal} {\bibinfo  {journal} {Adv. Funct. Mater.}\ }\textbf {\bibinfo {volume} {33}},\ \bibinfo {pages} {2307660} (\bibinfo {year} {2023})}\BibitemShut {NoStop}%
\bibitem [{\citenamefont {Ding}\ \emph {et~al.}(2026)\citenamefont {Ding}, \citenamefont {Luo}, \citenamefont {Fu}, \citenamefont {Li}, \citenamefont {Hu}, \citenamefont {Wang}, \citenamefont {Yu}, \citenamefont {Zhao}, \citenamefont {Liu}, \citenamefont {Fan}, \citenamefont {Yin}, \citenamefont {Zhang}, \citenamefont {Guo},\ and\ \citenamefont {Gu}}]{Ding_AN_2026}%
  \BibitemOpen
  \bibfield  {author} {\bibinfo {author} {\bibfnamefont {X.}~\bibnamefont {Ding}}, \bibinfo {author} {\bibfnamefont {C.}~\bibnamefont {Luo}}, \bibinfo {author} {\bibfnamefont {Z.}~\bibnamefont {Fu}}, \bibinfo {author} {\bibfnamefont {S.}~\bibnamefont {Li}}, \bibinfo {author} {\bibfnamefont {N.}~\bibnamefont {Hu}}, \bibinfo {author} {\bibfnamefont {Y.}~\bibnamefont {Wang}}, \bibinfo {author} {\bibfnamefont {Z.}~\bibnamefont {Yu}}, \bibinfo {author} {\bibfnamefont {J.}~\bibnamefont {Zhao}}, \bibinfo {author} {\bibfnamefont {B.}~\bibnamefont {Liu}}, \bibinfo {author} {\bibfnamefont {X.}~\bibnamefont {Fan}}, \bibinfo {author} {\bibfnamefont {W.}~\bibnamefont {Yin}}, \bibinfo {author} {\bibfnamefont {X.}~\bibnamefont {Zhang}}, \bibinfo {author} {\bibfnamefont {Y.}~\bibnamefont {Guo}},\ and\ \bibinfo {author} {\bibfnamefont {C.}~\bibnamefont {Gu}},\ }\bibfield  {title} {\bibinfo {title} {Multidimensional emission control of {CsPbI$_3$} quantum dots using plasmonic quasi-bound states in the continuum},\ }\href
  {https://doi.org/10.1021/acsnano.6c08845} {\bibfield  {journal} {\bibinfo  {journal} {ACS Nano}\ }\textbf {\bibinfo {volume} {20}},\ \bibinfo {pages} {19832} (\bibinfo {year} {2026})}\BibitemShut {NoStop}%
\bibitem [{\citenamefont {Pellegrini}\ \emph {et~al.}(2009)\citenamefont {Pellegrini}, \citenamefont {Mattei},\ and\ \citenamefont {Mazzoldi}}]{Pellegrini_AN_2009}%
  \BibitemOpen
  \bibfield  {author} {\bibinfo {author} {\bibfnamefont {G.}~\bibnamefont {Pellegrini}}, \bibinfo {author} {\bibfnamefont {G.}~\bibnamefont {Mattei}},\ and\ \bibinfo {author} {\bibfnamefont {P.}~\bibnamefont {Mazzoldi}},\ }\bibfield  {title} {\bibinfo {title} {Light extraction with dielectric nanoantenna arrays},\ }\href {https://doi.org/10.1021/nn900481v} {\bibfield  {journal} {\bibinfo  {journal} {ACS Nano}\ }\textbf {\bibinfo {volume} {3}},\ \bibinfo {pages} {2715} (\bibinfo {year} {2009})}\BibitemShut {NoStop}%
\bibitem [{\citenamefont {Rutckaia}\ \emph {et~al.}(2021)\citenamefont {Rutckaia}, \citenamefont {Heyroth}, \citenamefont {Schmidt}, \citenamefont {Novikov}, \citenamefont {Shaleev}, \citenamefont {Savelev}, \citenamefont {Schilling},\ and\ \citenamefont {Petrov}}]{Rutckaia_APh_2021}%
  \BibitemOpen
  \bibfield  {author} {\bibinfo {author} {\bibfnamefont {V.}~\bibnamefont {Rutckaia}}, \bibinfo {author} {\bibfnamefont {F.}~\bibnamefont {Heyroth}}, \bibinfo {author} {\bibfnamefont {G.}~\bibnamefont {Schmidt}}, \bibinfo {author} {\bibfnamefont {A.}~\bibnamefont {Novikov}}, \bibinfo {author} {\bibfnamefont {M.}~\bibnamefont {Shaleev}}, \bibinfo {author} {\bibfnamefont {R.~S.}\ \bibnamefont {Savelev}}, \bibinfo {author} {\bibfnamefont {J.}~\bibnamefont {Schilling}},\ and\ \bibinfo {author} {\bibfnamefont {M.}~\bibnamefont {Petrov}},\ }\bibfield  {title} {\bibinfo {title} {Coupling of germanium quantum dots with collective sub-radiant modes of silicon nanopillar arrays},\ }\href {https://doi.org/10.1021/acsphotonics.0c01319} {\bibfield  {journal} {\bibinfo  {journal} {ACS Photonics}\ }\textbf {\bibinfo {volume} {8}},\ \bibinfo {pages} {209} (\bibinfo {year} {2021})}\BibitemShut {NoStop}%
\bibitem [{\citenamefont {Liu}\ \emph {et~al.}(2026)\citenamefont {Liu}, \citenamefont {Wang}, \citenamefont {Guo}, \citenamefont {Hu}, \citenamefont {Li}, \citenamefont {Mi}, \citenamefont {Wang}, \citenamefont {Hao},\ and\ \citenamefont {Chen}}]{Liu_IEEE_2026}%
  \BibitemOpen
  \bibfield  {author} {\bibinfo {author} {\bibfnamefont {C.}~\bibnamefont {Liu}}, \bibinfo {author} {\bibfnamefont {Z.}~\bibnamefont {Wang}}, \bibinfo {author} {\bibfnamefont {D.}~\bibnamefont {Guo}}, \bibinfo {author} {\bibfnamefont {Y.}~\bibnamefont {Hu}}, \bibinfo {author} {\bibfnamefont {L.}~\bibnamefont {Li}}, \bibinfo {author} {\bibfnamefont {X.}~\bibnamefont {Mi}}, \bibinfo {author} {\bibfnamefont {Y.}~\bibnamefont {Wang}}, \bibinfo {author} {\bibfnamefont {Y.}~\bibnamefont {Hao}},\ and\ \bibinfo {author} {\bibfnamefont {Z.}~\bibnamefont {Chen}},\ }\bibfield  {title} {\bibinfo {title} {Fluorescence enhancement based on bound states in the continuum in silicon dimer metasurface},\ }\href {https://doi.org/10.1109/TAP.2025.3634212} {\bibfield  {journal} {\bibinfo  {journal} {IEEE Trans. Antennas Propag.}\ }\textbf {\bibinfo {volume} {74}},\ \bibinfo {pages} {1503} (\bibinfo {year} {2026})}\BibitemShut {NoStop}%
\bibitem [{\citenamefont {Zhu}\ \emph {et~al.}(2020)\citenamefont {Zhu}, \citenamefont {Yuan}, \citenamefont {Zeng},\ and\ \citenamefont {Xia}}]{Zhu_AOM_2020}%
  \BibitemOpen
  \bibfield  {author} {\bibinfo {author} {\bibfnamefont {L.}~\bibnamefont {Zhu}}, \bibinfo {author} {\bibfnamefont {S.}~\bibnamefont {Yuan}}, \bibinfo {author} {\bibfnamefont {C.}~\bibnamefont {Zeng}},\ and\ \bibinfo {author} {\bibfnamefont {J.}~\bibnamefont {Xia}},\ }\bibfield  {title} {\bibinfo {title} {Manipulating photoluminescence of carbon {G}-center in silicon metasurface with optical bound states in the continuum},\ }\href {https://doi.org/10.1002/adom.201901830} {\bibfield  {journal} {\bibinfo  {journal} {Adv. Opt. Mater.}\ }\textbf {\bibinfo {volume} {8}},\ \bibinfo {pages} {1901830} (\bibinfo {year} {2020})}\BibitemShut {NoStop}%
\bibitem [{\citenamefont {Marangi}\ \emph {et~al.}(2025)\citenamefont {Marangi}, \citenamefont {Dubrovkin}, \citenamefont {Vetlugin}, \citenamefont {Adamo},\ and\ \citenamefont {Soci}}]{Marangi_arxiv_2025}%
  \BibitemOpen
  \bibfield  {author} {\bibinfo {author} {\bibfnamefont {M.}~\bibnamefont {Marangi}}, \bibinfo {author} {\bibfnamefont {A.~M.}\ \bibnamefont {Dubrovkin}}, \bibinfo {author} {\bibfnamefont {A.~N.}\ \bibnamefont {Vetlugin}}, \bibinfo {author} {\bibfnamefont {G.}~\bibnamefont {Adamo}},\ and\ \bibinfo {author} {\bibfnamefont {C.}~\bibnamefont {Soci}},\ }\href@noop {} {\bibinfo {title} {Enhanced cooperativity of {J}-exciton-polaritons in dielectric {BIC} metasurfaces}} (\bibinfo {year} {2025}),\ \Eprint {https://arxiv.org/abs/2511.08103} {arXiv:2511.08103 [physics.app-ph]} \BibitemShut {NoStop}%
\bibitem [{\citenamefont {Canales}\ \emph {et~al.}(2021)\citenamefont {Canales}, \citenamefont {Baranov}, \citenamefont {Antosiewicz},\ and\ \citenamefont {Shegai}}]{Canales_JCP_2021}%
  \BibitemOpen
  \bibfield  {author} {\bibinfo {author} {\bibfnamefont {A.}~\bibnamefont {Canales}}, \bibinfo {author} {\bibfnamefont {D.~G.}\ \bibnamefont {Baranov}}, \bibinfo {author} {\bibfnamefont {T.~J.}\ \bibnamefont {Antosiewicz}},\ and\ \bibinfo {author} {\bibfnamefont {T.}~\bibnamefont {Shegai}},\ }\bibfield  {title} {\bibinfo {title} {Abundance of cavity-free polaritonic states in resonant materials and nanostructures},\ }\href {https://doi.org/10.1063/5.0033352} {\bibfield  {journal} {\bibinfo  {journal} {J. Chem. Phys.}\ }\textbf {\bibinfo {volume} {154}},\ \bibinfo {pages} {024701} (\bibinfo {year} {2021})}\BibitemShut {NoStop}%
\bibitem [{\citenamefont {Bychek}\ \emph {et~al.}(2025)\citenamefont {Bychek}, \citenamefont {Holzinger},\ and\ \citenamefont {Ritsch}}]{Bychek_PRL_2025}%
  \BibitemOpen
  \bibfield  {author} {\bibinfo {author} {\bibfnamefont {A.}~\bibnamefont {Bychek}}, \bibinfo {author} {\bibfnamefont {R.}~\bibnamefont {Holzinger}},\ and\ \bibinfo {author} {\bibfnamefont {H.}~\bibnamefont {Ritsch}},\ }\bibfield  {title} {\bibinfo {title} {Nanoscale mirrorless superradiant lasing},\ }\href {https://doi.org/10.1103/rbs2-2pd5} {\bibfield  {journal} {\bibinfo  {journal} {Physical Review Letters}\ }\textbf {\bibinfo {volume} {135}},\ \bibinfo {pages} {143601} (\bibinfo {year} {2025})}\BibitemShut {NoStop}%
\bibitem [{\citenamefont {Zhao}\ \emph {et~al.}(2025)\citenamefont {Zhao}, \citenamefont {Paul},\ and\ \citenamefont {Forrest}}]{Zhao_AM_2025}%
  \BibitemOpen
  \bibfield  {author} {\bibinfo {author} {\bibfnamefont {H.}~\bibnamefont {Zhao}}, \bibinfo {author} {\bibfnamefont {S.}~\bibnamefont {Paul}},\ and\ \bibinfo {author} {\bibfnamefont {S.~R.}\ \bibnamefont {Forrest}},\ }\bibfield  {title} {\bibinfo {title} {Increasing the stability of deep blue phosphor-sensitized {OLEDs} using the polariton-enhanced {P}urcell effect},\ }\href {https://doi.org/10.1002/adma.202507556} {\bibfield  {journal} {\bibinfo  {journal} {Advanced Materials}\ }\textbf {\bibinfo {volume} {37}},\ \bibinfo {pages} {2507556} (\bibinfo {year} {2025})}\BibitemShut {NoStop}%
\bibitem [{\citenamefont {Zhao}\ \emph {et~al.}(2024)\citenamefont {Zhao}, \citenamefont {Arneson}, \citenamefont {Fan},\ and\ \citenamefont {Forrest}}]{Zhao_N_2024}%
  \BibitemOpen
  \bibfield  {author} {\bibinfo {author} {\bibfnamefont {H.}~\bibnamefont {Zhao}}, \bibinfo {author} {\bibfnamefont {C.~E.}\ \bibnamefont {Arneson}}, \bibinfo {author} {\bibfnamefont {D.}~\bibnamefont {Fan}},\ and\ \bibinfo {author} {\bibfnamefont {S.~R.}\ \bibnamefont {Forrest}},\ }\bibfield  {title} {\bibinfo {title} {Stable blue phosphorescent organic {LEDs} that use polariton-enhanced {P}urcell effects},\ }\href {https://doi.org/10.1038/s41586-023-06976-8} {\bibfield  {journal} {\bibinfo  {journal} {Nature}\ }\textbf {\bibinfo {volume} {626}},\ \bibinfo {pages} {300} (\bibinfo {year} {2024})}\BibitemShut {NoStop}%
\bibitem [{\citenamefont {Zhen}\ \emph {et~al.}(2013)\citenamefont {Zhen}, \citenamefont {Chua}, \citenamefont {Lee}, \citenamefont {Rodriguez}, \citenamefont {Liang}, \citenamefont {Johnson}, \citenamefont {Joannopoulos}, \citenamefont {Solja{\v{c}}i{\'{c}}},\ and\ \citenamefont {Shapira}}]{Zhen_PNAS_2013}%
  \BibitemOpen
  \bibfield  {author} {\bibinfo {author} {\bibfnamefont {B.}~\bibnamefont {Zhen}}, \bibinfo {author} {\bibfnamefont {S.-L.}\ \bibnamefont {Chua}}, \bibinfo {author} {\bibfnamefont {J.}~\bibnamefont {Lee}}, \bibinfo {author} {\bibfnamefont {A.~W.}\ \bibnamefont {Rodriguez}}, \bibinfo {author} {\bibfnamefont {X.}~\bibnamefont {Liang}}, \bibinfo {author} {\bibfnamefont {S.~G.}\ \bibnamefont {Johnson}}, \bibinfo {author} {\bibfnamefont {J.~D.}\ \bibnamefont {Joannopoulos}}, \bibinfo {author} {\bibfnamefont {M.}~\bibnamefont {Solja{\v{c}}i{\'{c}}}},\ and\ \bibinfo {author} {\bibfnamefont {O.}~\bibnamefont {Shapira}},\ }\bibfield  {title} {\bibinfo {title} {Enabling enhanced emission and low-threshold lasing of organic molecules using special {F}ano resonances of macroscopic photonic crystals},\ }\href {https://doi.org/10.1073/pnas.1311866110} {\bibfield  {journal} {\bibinfo  {journal} {Proceedings of the National Academy of Sciences}\ }\textbf {\bibinfo {volume} {110}},\ \bibinfo {pages} {13711} (\bibinfo {year}
  {2013})}\BibitemShut {NoStop}%
\bibitem [{\citenamefont {Romeira}\ and\ \citenamefont {Fiore}(2018)}]{Romeira_IEEE_2018}%
  \BibitemOpen
  \bibfield  {author} {\bibinfo {author} {\bibfnamefont {B.}~\bibnamefont {Romeira}}\ and\ \bibinfo {author} {\bibfnamefont {A.}~\bibnamefont {Fiore}},\ }\bibfield  {title} {\bibinfo {title} {Purcell effect in the stimulated and spontaneous emission rates of nanoscale semiconductor lasers},\ }\href {https://doi.org/10.1109/jqe.2018.2802464} {\bibfield  {journal} {\bibinfo  {journal} {IEEE Journal of Quantum Electronics}\ }\textbf {\bibinfo {volume} {54}},\ \bibinfo {pages} {2000412} (\bibinfo {year} {2018})}\BibitemShut {NoStop}%
\bibitem [{\citenamefont {Gu}\ \emph {et~al.}(2013)\citenamefont {Gu}, \citenamefont {Livenere}, \citenamefont {Zhu}, \citenamefont {Narimanov},\ and\ \citenamefont {Noginov}}]{Gu_APL_2013}%
  \BibitemOpen
  \bibfield  {author} {\bibinfo {author} {\bibfnamefont {L.}~\bibnamefont {Gu}}, \bibinfo {author} {\bibfnamefont {J.}~\bibnamefont {Livenere}}, \bibinfo {author} {\bibfnamefont {G.}~\bibnamefont {Zhu}}, \bibinfo {author} {\bibfnamefont {E.~E.}\ \bibnamefont {Narimanov}},\ and\ \bibinfo {author} {\bibfnamefont {M.~A.}\ \bibnamefont {Noginov}},\ }\bibfield  {title} {\bibinfo {title} {Quest for organic plasmonics},\ }\href {https://doi.org/10.1063/1.4813240} {\bibfield  {journal} {\bibinfo  {journal} {Applied Physics Letters}\ }\textbf {\bibinfo {volume} {103}},\ \bibinfo {pages} {021104} (\bibinfo {year} {2013})}\BibitemShut {NoStop}%
\bibitem [{\citenamefont {Gentile}\ \emph {et~al.}(2014)\citenamefont {Gentile}, \citenamefont {N{\'u}{\~n}ez-S{\'a}nchez},\ and\ \citenamefont {Barnes}}]{Gentile_NL_2014}%
  \BibitemOpen
  \bibfield  {author} {\bibinfo {author} {\bibfnamefont {M.~J.}\ \bibnamefont {Gentile}}, \bibinfo {author} {\bibfnamefont {S.}~\bibnamefont {N{\'u}{\~n}ez-S{\'a}nchez}},\ and\ \bibinfo {author} {\bibfnamefont {W.~L.}\ \bibnamefont {Barnes}},\ }\bibfield  {title} {\bibinfo {title} {Optical field-enhancement and subwavelength field-confinement using excitonic nanostructures},\ }\href {https://doi.org/10.1021/nl404712t} {\bibfield  {journal} {\bibinfo  {journal} {Nano Letters}\ }\textbf {\bibinfo {volume} {14}},\ \bibinfo {pages} {2339} (\bibinfo {year} {2014})}\BibitemShut {NoStop}%
\bibitem [{\citenamefont {Holder}\ \emph {et~al.}(2023)\citenamefont {Holder}, \citenamefont {Est{\'e}vez‐Varela}, \citenamefont {Pastoriza‐Santos}, \citenamefont {Lopez‐Garcia}, \citenamefont {Oulton},\ and\ \citenamefont {N{\'u}{\~n}ez‐S{\'a}nchez}}]{Holder_NP_2023}%
  \BibitemOpen
  \bibfield  {author} {\bibinfo {author} {\bibfnamefont {S.~T.}\ \bibnamefont {Holder}}, \bibinfo {author} {\bibfnamefont {C.}~\bibnamefont {Est{\'e}vez‐Varela}}, \bibinfo {author} {\bibfnamefont {I.}~\bibnamefont {Pastoriza‐Santos}}, \bibinfo {author} {\bibfnamefont {M.}~\bibnamefont {Lopez‐Garcia}}, \bibinfo {author} {\bibfnamefont {R.}~\bibnamefont {Oulton}},\ and\ \bibinfo {author} {\bibfnamefont {S.}~\bibnamefont {N{\'u}{\~n}ez‐S{\'a}nchez}},\ }\bibfield  {title} {\bibinfo {title} {Bio‐inspired building blocks for all‐organic metamaterials from visible to near‐infrared},\ }\href {https://doi.org/10.1515/nanoph-2022-0690} {\bibfield  {journal} {\bibinfo  {journal} {Nanophotonics}\ }\textbf {\bibinfo {volume} {12}},\ \bibinfo {pages} {307} (\bibinfo {year} {2023})}\BibitemShut {NoStop}%
\bibitem [{\citenamefont {Kang}\ \emph {et~al.}(2022)\citenamefont {Kang}, \citenamefont {KK}, \citenamefont {Jeon}, \citenamefont {Kim}, \citenamefont {Chen}, \citenamefont {Kim}, \citenamefont {Kim}, \citenamefont {Lee}, \citenamefont {Westerlund},\ and\ \citenamefont {Jonsson}}]{Kang_AS_2022}%
  \BibitemOpen
  \bibfield  {author} {\bibinfo {author} {\bibfnamefont {E.~S.~H.}\ \bibnamefont {Kang}}, \bibinfo {author} {\bibfnamefont {S.}~\bibnamefont {KK}}, \bibinfo {author} {\bibfnamefont {I.}~\bibnamefont {Jeon}}, \bibinfo {author} {\bibfnamefont {J.}~\bibnamefont {Kim}}, \bibinfo {author} {\bibfnamefont {S.}~\bibnamefont {Chen}}, \bibinfo {author} {\bibfnamefont {K.}~\bibnamefont {Kim}}, \bibinfo {author} {\bibfnamefont {K.}~\bibnamefont {Kim}}, \bibinfo {author} {\bibfnamefont {H.~S.}\ \bibnamefont {Lee}}, \bibinfo {author} {\bibfnamefont {F.}~\bibnamefont {Westerlund}},\ and\ \bibinfo {author} {\bibfnamefont {M.~P.}\ \bibnamefont {Jonsson}},\ }\bibfield  {title} {\bibinfo {title} {Organic anisotropic excitonic optical nanoantennas},\ }\href {https://doi.org/10.1002/advs.202201907} {\bibfield  {journal} {\bibinfo  {journal} {Adv. Sci.}\ }\textbf {\bibinfo {volume} {9}},\ \bibinfo {pages} {2201907} (\bibinfo {year} {2022})}\BibitemShut {NoStop}%
\bibitem [{\citenamefont {Lidzey}\ and\ \citenamefont {Coles}(2015)}]{Lidzey_PL_2015}%
  \BibitemOpen
  \bibfield  {author} {\bibinfo {author} {\bibfnamefont {D.~G.}\ \bibnamefont {Lidzey}}\ and\ \bibinfo {author} {\bibfnamefont {D.~M.}\ \bibnamefont {Coles}},\ }\bibinfo {title} {Organic and hybrid photonic crystals}\ (\bibinfo  {publisher} {Springer},\ \bibinfo {address} {Cham, Switzerland},\ \bibinfo {year} {2015})\ Chap.\ \bibinfo {chapter} {Strong Coupling in Organic and Hybrid-Semiconductor Microcavity Structures}, pp.\ \bibinfo {pages} {243--273}\BibitemShut {NoStop}%
\bibitem [{\citenamefont {Lee}\ \emph {et~al.}(2018)\citenamefont {Lee}, \citenamefont {Woo}, \citenamefont {Seo}, \citenamefont {An},\ and\ \citenamefont {Jun}}]{Lee_OME_2018}%
  \BibitemOpen
  \bibfield  {author} {\bibinfo {author} {\bibfnamefont {E.}~\bibnamefont {Lee}}, \bibinfo {author} {\bibfnamefont {B.~H.}\ \bibnamefont {Woo}}, \bibinfo {author} {\bibfnamefont {I.~C.}\ \bibnamefont {Seo}}, \bibinfo {author} {\bibfnamefont {S.-C.}\ \bibnamefont {An}},\ and\ \bibinfo {author} {\bibfnamefont {Y.~C.}\ \bibnamefont {Jun}},\ }\bibfield  {title} {\bibinfo {title} {Surface bound waves and optical interactions in excitonic thin films},\ }\href {https://doi.org/10.1364/ome.8.002687} {\bibfield  {journal} {\bibinfo  {journal} {Optical Materials Express}\ }\textbf {\bibinfo {volume} {8}},\ \bibinfo {pages} {2687} (\bibinfo {year} {2018})}\BibitemShut {NoStop}%
\bibitem [{\citenamefont {Takatori}\ \emph {et~al.}(2017)\citenamefont {Takatori}, \citenamefont {Okamoto}, \citenamefont {Ishibashi},\ and\ \citenamefont {Micheletto}}]{Takatori_OL_2017}%
  \BibitemOpen
  \bibfield  {author} {\bibinfo {author} {\bibfnamefont {K.}~\bibnamefont {Takatori}}, \bibinfo {author} {\bibfnamefont {T.}~\bibnamefont {Okamoto}}, \bibinfo {author} {\bibfnamefont {K.}~\bibnamefont {Ishibashi}},\ and\ \bibinfo {author} {\bibfnamefont {R.}~\bibnamefont {Micheletto}},\ }\bibfield  {title} {\bibinfo {title} {Surface exciton polaritons supported by a {J}-aggregate-dye/air interface at room temperature},\ }\href {https://doi.org/10.1364/ol.42.003876} {\bibfield  {journal} {\bibinfo  {journal} {Optics Letters}\ }\textbf {\bibinfo {volume} {42}},\ \bibinfo {pages} {3876} (\bibinfo {year} {2017})}\BibitemShut {NoStop}%
\bibitem [{\citenamefont {Woo}\ \emph {et~al.}(2017)\citenamefont {Woo}, \citenamefont {Seo}, \citenamefont {Lee}, \citenamefont {Kim}, \citenamefont {Kim}, \citenamefont {Lim}, \citenamefont {Jeong}, \citenamefont {Hwangbo},\ and\ \citenamefont {Jun}}]{Woo_APh_2017}%
  \BibitemOpen
  \bibfield  {author} {\bibinfo {author} {\bibfnamefont {B.~H.}\ \bibnamefont {Woo}}, \bibinfo {author} {\bibfnamefont {I.~C.}\ \bibnamefont {Seo}}, \bibinfo {author} {\bibfnamefont {E.}~\bibnamefont {Lee}}, \bibinfo {author} {\bibfnamefont {S.~Y.}\ \bibnamefont {Kim}}, \bibinfo {author} {\bibfnamefont {T.~Y.}\ \bibnamefont {Kim}}, \bibinfo {author} {\bibfnamefont {S.~C.}\ \bibnamefont {Lim}}, \bibinfo {author} {\bibfnamefont {H.~Y.}\ \bibnamefont {Jeong}}, \bibinfo {author} {\bibfnamefont {C.~K.}\ \bibnamefont {Hwangbo}},\ and\ \bibinfo {author} {\bibfnamefont {Y.~C.}\ \bibnamefont {Jun}},\ }\bibfield  {title} {\bibinfo {title} {Dispersion control of excitonic thin films for tailored superabsorption in the visible region},\ }\href {https://doi.org/10.1021/acsphotonics.6b01044} {\bibfield  {journal} {\bibinfo  {journal} {ACS Photonics}\ }\textbf {\bibinfo {volume} {4}},\ \bibinfo {pages} {1138} (\bibinfo {year} {2017})}\BibitemShut {NoStop}%
\bibitem [{\citenamefont {Dutta}\ and\ \citenamefont {Toppari}(2023)}]{Dutta_OME_2023}%
  \BibitemOpen
  \bibfield  {author} {\bibinfo {author} {\bibfnamefont {A.}~\bibnamefont {Dutta}}\ and\ \bibinfo {author} {\bibfnamefont {J.~J.}\ \bibnamefont {Toppari}},\ }\bibfield  {title} {\bibinfo {title} {Effect of molecular concentration on excitonic nanostructure based refractive index sensing and near-field enhanced spectroscopy},\ }\href {https://doi.org/10.1364/ome.497366} {\bibfield  {journal} {\bibinfo  {journal} {Optical Materials Express}\ }\textbf {\bibinfo {volume} {13}},\ \bibinfo {pages} {2426} (\bibinfo {year} {2023})}\BibitemShut {NoStop}%
\bibitem [{\citenamefont {Xu}\ \emph {et~al.}(2019)\citenamefont {Xu}, \citenamefont {Wu},\ and\ \citenamefont {Ang}}]{Xu_PRA_2019}%
  \BibitemOpen
  \bibfield  {author} {\bibinfo {author} {\bibfnamefont {Y.}~\bibnamefont {Xu}}, \bibinfo {author} {\bibfnamefont {L.}~\bibnamefont {Wu}},\ and\ \bibinfo {author} {\bibfnamefont {L.~K.}\ \bibnamefont {Ang}},\ }\bibfield  {title} {\bibinfo {title} {Surface exciton polaritons: a promising mechanism for refractive-index sensing},\ }\href {https://doi.org/10.1103/PhysRevApplied.12.024029} {\bibfield  {journal} {\bibinfo  {journal} {Physical Review Applied}\ }\textbf {\bibinfo {volume} {12}},\ \bibinfo {pages} {024029} (\bibinfo {year} {2019})}\BibitemShut {NoStop}%
\bibitem [{\citenamefont {Thomas}\ \emph {et~al.}(2025)\citenamefont {Thomas}, \citenamefont {Wardley},\ and\ \citenamefont {Barnes}}]{Thomas_PRL_2025}%
  \BibitemOpen
  \bibfield  {author} {\bibinfo {author} {\bibfnamefont {P.~A.}\ \bibnamefont {Thomas}}, \bibinfo {author} {\bibfnamefont {W.~P.}\ \bibnamefont {Wardley}},\ and\ \bibinfo {author} {\bibfnamefont {W.~L.}\ \bibnamefont {Barnes}},\ }\bibfield  {title} {\bibinfo {title} {Generating phase singularities using surface exciton polaritons in an organic natural hyperbolic material},\ }\href {https://doi.org/10.1103/sj4r-cb56} {\bibfield  {journal} {\bibinfo  {journal} {Phys. Rev. Lett.}\ }\textbf {\bibinfo {volume} {135}},\ \bibinfo {pages} {146906} (\bibinfo {year} {2025})}\BibitemShut {NoStop}%
\bibitem [{\citenamefont {Cacciola}\ \emph {et~al.}(2015)\citenamefont {Cacciola}, \citenamefont {Triolo}, \citenamefont {Di~Stefano}, \citenamefont {Genco}, \citenamefont {Mazzeo}, \citenamefont {Saija}, \citenamefont {Patan\`{e}},\ and\ \citenamefont {Savasta}}]{Cacciola_APh_2015}%
  \BibitemOpen
  \bibfield  {author} {\bibinfo {author} {\bibfnamefont {A.}~\bibnamefont {Cacciola}}, \bibinfo {author} {\bibfnamefont {C.}~\bibnamefont {Triolo}}, \bibinfo {author} {\bibfnamefont {O.}~\bibnamefont {Di~Stefano}}, \bibinfo {author} {\bibfnamefont {A.}~\bibnamefont {Genco}}, \bibinfo {author} {\bibfnamefont {M.}~\bibnamefont {Mazzeo}}, \bibinfo {author} {\bibfnamefont {R.}~\bibnamefont {Saija}}, \bibinfo {author} {\bibfnamefont {S.}~\bibnamefont {Patan\`{e}}},\ and\ \bibinfo {author} {\bibfnamefont {S.}~\bibnamefont {Savasta}},\ }\bibfield  {title} {\bibinfo {title} {Subdiffraction light concentration by {J}-aggregate nanostructures},\ }\href {https://doi.org/10.1021/acsphotonics.5b00197} {\bibfield  {journal} {\bibinfo  {journal} {ACS Photonics}\ }\textbf {\bibinfo {volume} {2}},\ \bibinfo {pages} {971} (\bibinfo {year} {2015})}\BibitemShut {NoStop}%
\bibitem [{\citenamefont {Gentile}\ \emph {et~al.}(2016)\citenamefont {Gentile}, \citenamefont {Horsley},\ and\ \citenamefont {Barnes}}]{Gentile_JO_2016}%
  \BibitemOpen
  \bibfield  {author} {\bibinfo {author} {\bibfnamefont {M.~J.}\ \bibnamefont {Gentile}}, \bibinfo {author} {\bibfnamefont {S.~A.~R.}\ \bibnamefont {Horsley}},\ and\ \bibinfo {author} {\bibfnamefont {W.~L.}\ \bibnamefont {Barnes}},\ }\bibfield  {title} {\bibinfo {title} {Localized exciton-polariton modes in dye-doped nanospheres: a quantum approach},\ }\href {https://doi.org/10.1088/2040-8978/18/1/015001} {\bibfield  {journal} {\bibinfo  {journal} {Journal of Optics}\ }\textbf {\bibinfo {volume} {18}},\ \bibinfo {pages} {015001} (\bibinfo {year} {2016})}\BibitemShut {NoStop}%
\bibitem [{\citenamefont {Gentile}\ and\ \citenamefont {Barnes}(2017)}]{Gentile_JO_2017}%
  \BibitemOpen
  \bibfield  {author} {\bibinfo {author} {\bibfnamefont {M.~J.}\ \bibnamefont {Gentile}}\ and\ \bibinfo {author} {\bibfnamefont {W.~L.}\ \bibnamefont {Barnes}},\ }\bibfield  {title} {\bibinfo {title} {Hybridised exciton-polariton resonances in core-shell nanoparticles},\ }\href {https://doi.org/10.1088/2040-8986/aa5517} {\bibfield  {journal} {\bibinfo  {journal} {Journal of Optics}\ }\textbf {\bibinfo {volume} {19}},\ \bibinfo {pages} {035003} (\bibinfo {year} {2017})}\BibitemShut {NoStop}%
\bibitem [{\citenamefont {Est{\'e}vez‐Varela}\ \emph {et~al.}(2025)\citenamefont {Est{\'e}vez‐Varela}, \citenamefont {Gama}, \citenamefont {Castillo}, \citenamefont {Miranda}, \citenamefont {De~Beule}, \citenamefont {P{\'e}rez‐Juste}, \citenamefont {Lopez‐Garcia}, \citenamefont {Pastoriza‐Santos},\ and\ \citenamefont {N{\'u}{\~n}ez‐S{\'a}nchez}}]{Varela_AOM_2025}%
  \BibitemOpen
  \bibfield  {author} {\bibinfo {author} {\bibfnamefont {C.}~\bibnamefont {Est{\'e}vez‐Varela}}, \bibinfo {author} {\bibfnamefont {J.~N.}\ \bibnamefont {Gama}}, \bibinfo {author} {\bibfnamefont {M.}~\bibnamefont {Castillo}}, \bibinfo {author} {\bibfnamefont {A.}~\bibnamefont {Miranda}}, \bibinfo {author} {\bibfnamefont {P.~A.}\ \bibnamefont {De~Beule}}, \bibinfo {author} {\bibfnamefont {J.}~\bibnamefont {P{\'e}rez‐Juste}}, \bibinfo {author} {\bibfnamefont {M.}~\bibnamefont {Lopez‐Garcia}}, \bibinfo {author} {\bibfnamefont {I.}~\bibnamefont {Pastoriza‐Santos}},\ and\ \bibinfo {author} {\bibfnamefont {S.}~\bibnamefont {N{\'u}{\~n}ez‐S{\'a}nchez}},\ }\bibfield  {title} {\bibinfo {title} {Room‐temperature surface exciton polaritons in colloidal {J}-aggregate flakes},\ }\href {https://doi.org/10.1002/adom.202502346} {\bibfield  {journal} {\bibinfo  {journal} {Adv. Optical Mater.}\ }\textbf {\bibinfo {volume} {13}},\ \bibinfo {pages} {e02346} (\bibinfo {year} {2025})}\BibitemShut {NoStop}%
\bibitem [{\citenamefont {Dutta}\ and\ \citenamefont {Toppari}(2024)}]{Dutta_PRB_2024}%
  \BibitemOpen
  \bibfield  {author} {\bibinfo {author} {\bibfnamefont {A.}~\bibnamefont {Dutta}}\ and\ \bibinfo {author} {\bibfnamefont {J.~J.}\ \bibnamefont {Toppari}},\ }\bibfield  {title} {\bibinfo {title} {Weak and strong coupling properties of surface excitons},\ }\href {https://doi.org/10.1103/PhysRevB.109.165117} {\bibfield  {journal} {\bibinfo  {journal} {Phys. Rev. B}\ }\textbf {\bibinfo {volume} {109}},\ \bibinfo {pages} {165117} (\bibinfo {year} {2024})}\BibitemShut {NoStop}%
\bibitem [{\citenamefont {Humphrey}\ \emph {et~al.}(2016)\citenamefont {Humphrey}, \citenamefont {Gentile},\ and\ \citenamefont {Barnes}}]{Humphrey_JO_2016}%
  \BibitemOpen
  \bibfield  {author} {\bibinfo {author} {\bibfnamefont {A.~D.}\ \bibnamefont {Humphrey}}, \bibinfo {author} {\bibfnamefont {M.~J.}\ \bibnamefont {Gentile}},\ and\ \bibinfo {author} {\bibfnamefont {W.~L.}\ \bibnamefont {Barnes}},\ }\bibfield  {title} {\bibinfo {title} {Excitonic surface lattice resonances},\ }\href {https://doi.org/10.1088/2040-8978/18/8/085004} {\bibfield  {journal} {\bibinfo  {journal} {Journal of Optics}\ }\textbf {\bibinfo {volume} {18}},\ \bibinfo {pages} {085004} (\bibinfo {year} {2016})}\BibitemShut {NoStop}%
\bibitem [{\citenamefont {Maier}(2007)}]{Maier_plas_2007}%
  \BibitemOpen
  \bibfield  {author} {\bibinfo {author} {\bibfnamefont {S.~A.}\ \bibnamefont {Maier}},\ }\href {https://doi.org/10.1007/0-387-37825-1} {\emph {\bibinfo {title} {Plasmonics: Fundamentals and Applications}}}\ (\bibinfo  {publisher} {Springer},\ \bibinfo {address} {New York, NY},\ \bibinfo {year} {2007})\BibitemShut {NoStop}%
\bibitem [{\citenamefont {Wang}\ \emph {et~al.}(2018)\citenamefont {Wang}, \citenamefont {Ramezani}, \citenamefont {V{\"a}kev{\"a}inen}, \citenamefont {T{\"o}rm{\"a}}, \citenamefont {Rivas},\ and\ \citenamefont {Odom}}]{Wang_MT_2018}%
  \BibitemOpen
  \bibfield  {author} {\bibinfo {author} {\bibfnamefont {W.}~\bibnamefont {Wang}}, \bibinfo {author} {\bibfnamefont {M.}~\bibnamefont {Ramezani}}, \bibinfo {author} {\bibfnamefont {A.~I.}\ \bibnamefont {V{\"a}kev{\"a}inen}}, \bibinfo {author} {\bibfnamefont {P.}~\bibnamefont {T{\"o}rm{\"a}}}, \bibinfo {author} {\bibfnamefont {J.~G.}\ \bibnamefont {Rivas}},\ and\ \bibinfo {author} {\bibfnamefont {T.~W.}\ \bibnamefont {Odom}},\ }\bibfield  {title} {\bibinfo {title} {The rich photonic world of plasmonic nanoparticle arrays},\ }\href {https://doi.org/10.1016/j.mattod.2017.09.002} {\bibfield  {journal} {\bibinfo  {journal} {Mater. Today}\ }\textbf {\bibinfo {volume} {21}},\ \bibinfo {pages} {303} (\bibinfo {year} {2018})}\BibitemShut {NoStop}%
\bibitem [{\citenamefont {Kravets}\ \emph {et~al.}(2018)\citenamefont {Kravets}, \citenamefont {Kabashin}, \citenamefont {Barnes},\ and\ \citenamefont {Grigorenko}}]{Kravets_CR_2018}%
  \BibitemOpen
  \bibfield  {author} {\bibinfo {author} {\bibfnamefont {V.~G.}\ \bibnamefont {Kravets}}, \bibinfo {author} {\bibfnamefont {A.~V.}\ \bibnamefont {Kabashin}}, \bibinfo {author} {\bibfnamefont {W.~L.}\ \bibnamefont {Barnes}},\ and\ \bibinfo {author} {\bibfnamefont {A.~N.}\ \bibnamefont {Grigorenko}},\ }\bibfield  {title} {\bibinfo {title} {Plasmonic surface lattice resonances: a review of properties and applications},\ }\href {https://doi.org/10.1021/acs.chemrev.8b00243} {\bibfield  {journal} {\bibinfo  {journal} {Chemical Reviews}\ }\textbf {\bibinfo {volume} {118}},\ \bibinfo {pages} {5912} (\bibinfo {year} {2018})}\BibitemShut {NoStop}%
\bibitem [{\citenamefont {Khlopin}\ \emph {et~al.}(2017)\citenamefont {Khlopin}, \citenamefont {Laux}, \citenamefont {Wardley}, \citenamefont {Martin}, \citenamefont {Wurtz}, \citenamefont {Plain}, \citenamefont {Bonod}, \citenamefont {Zayats}, \citenamefont {Dickson},\ and\ \citenamefont {G{\'e}rard}}]{Khlopin_JOSAB_2017}%
  \BibitemOpen
  \bibfield  {author} {\bibinfo {author} {\bibfnamefont {D.}~\bibnamefont {Khlopin}}, \bibinfo {author} {\bibfnamefont {F.}~\bibnamefont {Laux}}, \bibinfo {author} {\bibfnamefont {W.~P.}\ \bibnamefont {Wardley}}, \bibinfo {author} {\bibfnamefont {J.}~\bibnamefont {Martin}}, \bibinfo {author} {\bibfnamefont {G.~A.}\ \bibnamefont {Wurtz}}, \bibinfo {author} {\bibfnamefont {J.}~\bibnamefont {Plain}}, \bibinfo {author} {\bibfnamefont {N.}~\bibnamefont {Bonod}}, \bibinfo {author} {\bibfnamefont {A.~V.}\ \bibnamefont {Zayats}}, \bibinfo {author} {\bibfnamefont {W.}~\bibnamefont {Dickson}},\ and\ \bibinfo {author} {\bibfnamefont {D.}~\bibnamefont {G{\'e}rard}},\ }\bibfield  {title} {\bibinfo {title} {Lattice modes and plasmonic linewidth engineering in gold and aluminum nanoparticle arrays},\ }\href {https://doi.org/10.1364/JOSAB.34.000691} {\bibfield  {journal} {\bibinfo  {journal} {J. Opt. Soc. Am. B}\ }\textbf {\bibinfo {volume} {34}},\ \bibinfo {pages} {691} (\bibinfo {year} {2017})}\BibitemShut {NoStop}%
\bibitem [{\citenamefont {Castellanos}\ \emph {et~al.}(2020)\citenamefont {Castellanos}, \citenamefont {Murai}, \citenamefont {Raziman}, \citenamefont {Wang}, \citenamefont {Ramezani}, \citenamefont {Curto},\ and\ \citenamefont {G{\'o}mez~Rivas}}]{Castellanos_APh_2020}%
  \BibitemOpen
  \bibfield  {author} {\bibinfo {author} {\bibfnamefont {G.~W.}\ \bibnamefont {Castellanos}}, \bibinfo {author} {\bibfnamefont {S.}~\bibnamefont {Murai}}, \bibinfo {author} {\bibfnamefont {T.~V.}\ \bibnamefont {Raziman}}, \bibinfo {author} {\bibfnamefont {S.}~\bibnamefont {Wang}}, \bibinfo {author} {\bibfnamefont {M.}~\bibnamefont {Ramezani}}, \bibinfo {author} {\bibfnamefont {A.~G.}\ \bibnamefont {Curto}},\ and\ \bibinfo {author} {\bibfnamefont {J.}~\bibnamefont {G{\'o}mez~Rivas}},\ }\bibfield  {title} {\bibinfo {title} {Exciton-polaritons with magnetic and electric character in all-dielectric metasurfaces},\ }\href {https://doi.org/10.1021/acsphotonics.0c00063} {\bibfield  {journal} {\bibinfo  {journal} {ACS Photonics}\ }\textbf {\bibinfo {volume} {7}},\ \bibinfo {pages} {1226} (\bibinfo {year} {2020})}\BibitemShut {NoStop}%
\bibitem [{\citenamefont {Heilmann}\ \emph {et~al.}(2020)\citenamefont {Heilmann}, \citenamefont {V{\"a}kev{\"a}inen}, \citenamefont {Martikainen},\ and\ \citenamefont {T{\"o}rm{\"a}}}]{Heilmann_NP_2020}%
  \BibitemOpen
  \bibfield  {author} {\bibinfo {author} {\bibfnamefont {R.}~\bibnamefont {Heilmann}}, \bibinfo {author} {\bibfnamefont {A.~I.}\ \bibnamefont {V{\"a}kev{\"a}inen}}, \bibinfo {author} {\bibfnamefont {J.-P.}\ \bibnamefont {Martikainen}},\ and\ \bibinfo {author} {\bibfnamefont {P.}~\bibnamefont {T{\"o}rm{\"a}}},\ }\bibfield  {title} {\bibinfo {title} {Strong coupling between organic dye molecules and lattice modes of a dielectric nanoparticle array},\ }\href {https://doi.org/10.1515/nanoph-2019-0371} {\bibfield  {journal} {\bibinfo  {journal} {Nanophotonics}\ }\textbf {\bibinfo {volume} {9}},\ \bibinfo {pages} {267} (\bibinfo {year} {2020})}\BibitemShut {NoStop}%
\bibitem [{\citenamefont {Zhang}\ \emph {et~al.}(2023)\citenamefont {Zhang}, \citenamefont {Liu}, \citenamefont {Lu}, \citenamefont {Bai}, \citenamefont {Zhang}, \citenamefont {Chen}, \citenamefont {Maier}, \citenamefont {G{\'o}mez~Rivas}, \citenamefont {Wang},\ and\ \citenamefont {Li}}]{Zhang_FR_2023}%
  \BibitemOpen
  \bibfield  {author} {\bibinfo {author} {\bibfnamefont {Z.}~\bibnamefont {Zhang}}, \bibinfo {author} {\bibfnamefont {P.}~\bibnamefont {Liu}}, \bibinfo {author} {\bibfnamefont {W.}~\bibnamefont {Lu}}, \bibinfo {author} {\bibfnamefont {P.}~\bibnamefont {Bai}}, \bibinfo {author} {\bibfnamefont {B.}~\bibnamefont {Zhang}}, \bibinfo {author} {\bibfnamefont {Z.}~\bibnamefont {Chen}}, \bibinfo {author} {\bibfnamefont {S.~A.}\ \bibnamefont {Maier}}, \bibinfo {author} {\bibfnamefont {J.}~\bibnamefont {G{\'o}mez~Rivas}}, \bibinfo {author} {\bibfnamefont {S.}~\bibnamefont {Wang}},\ and\ \bibinfo {author} {\bibfnamefont {X.}~\bibnamefont {Li}},\ }\bibfield  {title} {\bibinfo {title} {High-{Q} collective {M}ie resonances in monocrystalline silicon nanoantenna arrays for the visible light},\ }\href {https://doi.org/10.1016/j.fmre.2022.05.020} {\bibfield  {journal} {\bibinfo  {journal} {Fundam. Res.}\ }\textbf {\bibinfo {volume} {3}},\ \bibinfo {pages} {822} (\bibinfo {year} {2023})}\BibitemShut {NoStop}%
\bibitem [{\citenamefont {Evlyukhin}\ \emph {et~al.}(2010)\citenamefont {Evlyukhin}, \citenamefont {Reinhardt}, \citenamefont {Seidel}, \citenamefont {Luk'yanchuk},\ and\ \citenamefont {Chichkov}}]{Evlyukhin_PRB_2010}%
  \BibitemOpen
  \bibfield  {author} {\bibinfo {author} {\bibfnamefont {A.~B.}\ \bibnamefont {Evlyukhin}}, \bibinfo {author} {\bibfnamefont {C.}~\bibnamefont {Reinhardt}}, \bibinfo {author} {\bibfnamefont {A.}~\bibnamefont {Seidel}}, \bibinfo {author} {\bibfnamefont {B.~S.}\ \bibnamefont {Luk'yanchuk}},\ and\ \bibinfo {author} {\bibfnamefont {B.~N.}\ \bibnamefont {Chichkov}},\ }\bibfield  {title} {\bibinfo {title} {Optical response features of {S}i-nanoparticle arrays},\ }\href {https://doi.org/10.1103/PhysRevB.82.045404} {\bibfield  {journal} {\bibinfo  {journal} {Phys. Rev. B}\ }\textbf {\bibinfo {volume} {82}},\ \bibinfo {pages} {045404} (\bibinfo {year} {2010})}\BibitemShut {NoStop}%
\bibitem [{\citenamefont {Vahala}(2003)}]{Vahala_N_2003}%
  \BibitemOpen
  \bibfield  {author} {\bibinfo {author} {\bibfnamefont {K.~J.}\ \bibnamefont {Vahala}},\ }\bibfield  {title} {\bibinfo {title} {Optical microcavities},\ }\href {https://doi.org/10.1038/nature01939} {\bibfield  {journal} {\bibinfo  {journal} {Nature}\ }\textbf {\bibinfo {volume} {424}},\ \bibinfo {pages} {839} (\bibinfo {year} {2003})}\BibitemShut {NoStop}%
\bibitem [{\citenamefont {Dahlberg}\ \emph {et~al.}(2026)\citenamefont {Dahlberg}, \citenamefont {Gu\v{z}auskas}, \citenamefont {Mahmoudi}, \citenamefont {Lehikoinen}, \citenamefont {Volyniuk}, \citenamefont {Kumar}, \citenamefont {Berghuis}, \citenamefont {Qureshi}, \citenamefont {Keruckiene}, \citenamefont {Papachatzakis}, \citenamefont {Mamonov}, \citenamefont {Heilmann}, \citenamefont {Lyyra}, \citenamefont {Siltanen}, \citenamefont {Barnes}, \citenamefont {G\'{o}mez~Rivas}, \citenamefont {Daskalakis}, \citenamefont {Gra\v{z}ulevi\v{c}ius},\ and\ \citenamefont {T\"{o}rm\"{a}}}]{Dahlberg_NP_2026}%
  \BibitemOpen
  \bibfield  {author} {\bibinfo {author} {\bibfnamefont {A.~J.~J.}\ \bibnamefont {Dahlberg}}, \bibinfo {author} {\bibfnamefont {M.}~\bibnamefont {Gu\v{z}auskas}}, \bibinfo {author} {\bibfnamefont {M.}~\bibnamefont {Mahmoudi}}, \bibinfo {author} {\bibfnamefont {J.}~\bibnamefont {Lehikoinen}}, \bibinfo {author} {\bibfnamefont {D.}~\bibnamefont {Volyniuk}}, \bibinfo {author} {\bibfnamefont {M.}~\bibnamefont {Kumar}}, \bibinfo {author} {\bibfnamefont {A.~M.}\ \bibnamefont {Berghuis}}, \bibinfo {author} {\bibfnamefont {H.~A.}\ \bibnamefont {Qureshi}}, \bibinfo {author} {\bibfnamefont {R.}~\bibnamefont {Keruckiene}}, \bibinfo {author} {\bibfnamefont {M.~A.}\ \bibnamefont {Papachatzakis}}, \bibinfo {author} {\bibfnamefont {E.~A.}\ \bibnamefont {Mamonov}}, \bibinfo {author} {\bibfnamefont {R.}~\bibnamefont {Heilmann}}, \bibinfo {author} {\bibfnamefont {H.}~\bibnamefont {Lyyra}}, \bibinfo {author} {\bibfnamefont {O.}~\bibnamefont {Siltanen}}, \bibinfo {author} {\bibfnamefont {W.~L.}\ \bibnamefont {Barnes}}, \bibinfo
  {author} {\bibfnamefont {J.}~\bibnamefont {G\'{o}mez~Rivas}}, \bibinfo {author} {\bibfnamefont {K.~S.}\ \bibnamefont {Daskalakis}}, \bibinfo {author} {\bibfnamefont {J.~V.}\ \bibnamefont {Gra\v{z}ulevi\v{c}ius}},\ and\ \bibinfo {author} {\bibfnamefont {P.}~\bibnamefont {T\"{o}rm\"{a}}},\ }\bibfield  {title} {\bibinfo {title} {Nanoparticle arrays for efficient organic light-emitting diode emission management},\ }\href {https://doi.org/10.1002/nap2.70352} {\bibfield  {journal} {\bibinfo  {journal} {Nanophotonics}\ }\textbf {\bibinfo {volume} {15}},\ \bibinfo {pages} {e70352} (\bibinfo {year} {2026})}\BibitemShut {NoStop}%
\bibitem [{\citenamefont {Gedney}(2011)}]{Gedney_fdtd_2011}%
  \BibitemOpen
  \bibfield  {author} {\bibinfo {author} {\bibfnamefont {S.~D.}\ \bibnamefont {Gedney}},\ }\href {https://doi.org/10.1007/978-3-031-01712-4} {\emph {\bibinfo {title} {Introduction to the Finite-Difference Time-Domain ({FDTD}) Method for Electromagnetics}}}\ (\bibinfo  {publisher} {Springer, Cham},\ \bibinfo {address} {Cham, Switzerland},\ \bibinfo {year} {2011})\BibitemShut {NoStop}%
\bibitem [{\citenamefont {Rybin}\ \emph {et~al.}(2016)\citenamefont {Rybin}, \citenamefont {Mingaleev}, \citenamefont {Limonov},\ and\ \citenamefont {Kivshar}}]{Rybin_SR_2016}%
  \BibitemOpen
  \bibfield  {author} {\bibinfo {author} {\bibfnamefont {M.~V.}\ \bibnamefont {Rybin}}, \bibinfo {author} {\bibfnamefont {S.~F.}\ \bibnamefont {Mingaleev}}, \bibinfo {author} {\bibfnamefont {M.~F.}\ \bibnamefont {Limonov}},\ and\ \bibinfo {author} {\bibfnamefont {Y.~S.}\ \bibnamefont {Kivshar}},\ }\bibfield  {title} {\bibinfo {title} {Purcell effect and {L}amb shift as interference phenomena},\ }\href {https://doi.org/10.1038/srep20599} {\bibfield  {journal} {\bibinfo  {journal} {Scientific Reports}\ }\textbf {\bibinfo {volume} {6}},\ \bibinfo {pages} {20599} (\bibinfo {year} {2016})}\BibitemShut {NoStop}%
\bibitem [{\citenamefont {Novotny}\ and\ \citenamefont {Hecht}(2025)}]{Novotny_nano_2025}%
  \BibitemOpen
  \bibfield  {author} {\bibinfo {author} {\bibfnamefont {L.}~\bibnamefont {Novotny}}\ and\ \bibinfo {author} {\bibfnamefont {B.}~\bibnamefont {Hecht}},\ }\href {https://doi.org/10.1017/9781108781503} {\emph {\bibinfo {title} {Principles of Nano-Optics}}}\ (\bibinfo  {publisher} {Cambridge University Press},\ \bibinfo {address} {Cambridge},\ \bibinfo {year} {2025})\BibitemShut {NoStop}%
\bibitem [{\citenamefont {Fan}\ \emph {et~al.}(2021)\citenamefont {Fan}, \citenamefont {Sun}, \citenamefont {Hou}, \citenamefont {Wang}, \citenamefont {Liu},\ and\ \citenamefont {Fan}}]{Fan_EPJ_2021}%
  \BibitemOpen
  \bibfield  {author} {\bibinfo {author} {\bibfnamefont {G.}~\bibnamefont {Fan}}, \bibinfo {author} {\bibfnamefont {K.}~\bibnamefont {Sun}}, \bibinfo {author} {\bibfnamefont {Q.}~\bibnamefont {Hou}}, \bibinfo {author} {\bibfnamefont {Z.}~\bibnamefont {Wang}}, \bibinfo {author} {\bibfnamefont {Y.}~\bibnamefont {Liu}},\ and\ \bibinfo {author} {\bibfnamefont {R.}~\bibnamefont {Fan}},\ }\bibfield  {title} {\bibinfo {title} {Epsilon-negative media from the viewpoint of materials science},\ }\href {https://doi.org/10.1051/epjam/2021005} {\bibfield  {journal} {\bibinfo  {journal} {EPJ Appl. Metamat.}\ }\textbf {\bibinfo {volume} {8}},\ \bibinfo {pages} {11} (\bibinfo {year} {2021})}\BibitemShut {NoStop}%
\bibitem [{\citenamefont {Dutta}\ \emph {et~al.}(2022)\citenamefont {Dutta}, \citenamefont {Tiainen}, \citenamefont {Qureshi}, \citenamefont {Duarte},\ and\ \citenamefont {Toppari}}]{Dutta_OME_2022}%
  \BibitemOpen
  \bibfield  {author} {\bibinfo {author} {\bibfnamefont {A.}~\bibnamefont {Dutta}}, \bibinfo {author} {\bibfnamefont {V.}~\bibnamefont {Tiainen}}, \bibinfo {author} {\bibfnamefont {H.~A.}\ \bibnamefont {Qureshi}}, \bibinfo {author} {\bibfnamefont {L.}~\bibnamefont {Duarte}},\ and\ \bibinfo {author} {\bibfnamefont {J.~J.}\ \bibnamefont {Toppari}},\ }\bibfield  {title} {\bibinfo {title} {Modeling optical constants from the absorption of organic thin films using a modified {L}orentz oscillator model},\ }\href {https://doi.org/10.1364/ome.459938} {\bibfield  {journal} {\bibinfo  {journal} {Optical Materials Express}\ }\textbf {\bibinfo {volume} {12}},\ \bibinfo {pages} {2855} (\bibinfo {year} {2022})}\BibitemShut {NoStop}%
\bibitem [{\citenamefont {Hu}\ \emph {et~al.}(2018)\citenamefont {Hu}, \citenamefont {Khater}, \citenamefont {Salas-Montiel}, \citenamefont {Kratschmer}, \citenamefont {Engelmann}, \citenamefont {Green},\ and\ \citenamefont {Weiss}}]{Hu_SA_2018}%
  \BibitemOpen
  \bibfield  {author} {\bibinfo {author} {\bibfnamefont {S.}~\bibnamefont {Hu}}, \bibinfo {author} {\bibfnamefont {M.}~\bibnamefont {Khater}}, \bibinfo {author} {\bibfnamefont {R.}~\bibnamefont {Salas-Montiel}}, \bibinfo {author} {\bibfnamefont {E.}~\bibnamefont {Kratschmer}}, \bibinfo {author} {\bibfnamefont {S.}~\bibnamefont {Engelmann}}, \bibinfo {author} {\bibfnamefont {W.~M.~J.}\ \bibnamefont {Green}},\ and\ \bibinfo {author} {\bibfnamefont {S.~M.}\ \bibnamefont {Weiss}},\ }\bibfield  {title} {\bibinfo {title} {Experimental realization of deep-subwavelength confinement in dielectric optical resonators},\ }\href {https://doi.org/10.1126/sciadv.aat2355} {\bibfield  {journal} {\bibinfo  {journal} {Sci. Adv.}\ }\textbf {\bibinfo {volume} {4}},\ \bibinfo {pages} {eaat2355} (\bibinfo {year} {2018})}\BibitemShut {NoStop}%
\bibitem [{\citenamefont {Dutta}\ \emph {et~al.}(2021)\citenamefont {Dutta}, \citenamefont {Tiainen},\ and\ \citenamefont {Toppari}}]{Dutta_SN_2021}%
  \BibitemOpen
  \bibfield  {author} {\bibinfo {author} {\bibfnamefont {A.}~\bibnamefont {Dutta}}, \bibinfo {author} {\bibfnamefont {V.}~\bibnamefont {Tiainen}},\ and\ \bibinfo {author} {\bibfnamefont {J.~J.}\ \bibnamefont {Toppari}},\ }\bibfield  {title} {\bibinfo {title} {Optimizing geometry of low-{Q} all-metal {F}abry-{P}\'erot microcavity for fluorescence spectroscopy},\ }\href {https://doi.org/10.1088/2633-1357/abec2b} {\bibfield  {journal} {\bibinfo  {journal} {IOP SciNotes}\ }\textbf {\bibinfo {volume} {2}},\ \bibinfo {pages} {015205} (\bibinfo {year} {2021})}\BibitemShut {NoStop}%
\bibitem [{\citenamefont {Krasnok}\ \emph {et~al.}(2015)\citenamefont {Krasnok}, \citenamefont {Slobozhanyuk}, \citenamefont {Simovski}, \citenamefont {Tretyakov}, \citenamefont {Poddubny}, \citenamefont {Miroshnichenko}, \citenamefont {Kivshar},\ and\ \citenamefont {Belov}}]{Krasnok_SR_2015}%
  \BibitemOpen
  \bibfield  {author} {\bibinfo {author} {\bibfnamefont {A.~E.}\ \bibnamefont {Krasnok}}, \bibinfo {author} {\bibfnamefont {A.~P.}\ \bibnamefont {Slobozhanyuk}}, \bibinfo {author} {\bibfnamefont {C.~R.}\ \bibnamefont {Simovski}}, \bibinfo {author} {\bibfnamefont {S.~A.}\ \bibnamefont {Tretyakov}}, \bibinfo {author} {\bibfnamefont {A.~N.}\ \bibnamefont {Poddubny}}, \bibinfo {author} {\bibfnamefont {A.~E.}\ \bibnamefont {Miroshnichenko}}, \bibinfo {author} {\bibfnamefont {Y.~S.}\ \bibnamefont {Kivshar}},\ and\ \bibinfo {author} {\bibfnamefont {P.~A.}\ \bibnamefont {Belov}},\ }\bibfield  {title} {\bibinfo {title} {An antenna model for the {P}urcell effect},\ }\href {https://doi.org/10.1038/srep12956} {\bibfield  {journal} {\bibinfo  {journal} {Sci. Rep.}\ }\textbf {\bibinfo {volume} {5}},\ \bibinfo {pages} {12956} (\bibinfo {year} {2015})}\BibitemShut {NoStop}%
\bibitem [{\citenamefont {L{\"{u}}der}\ and\ \citenamefont {Gerken}(2019)}]{Hannes_OQE_2019}%
  \BibitemOpen
  \bibfield  {author} {\bibinfo {author} {\bibfnamefont {H.}~\bibnamefont {L{\"{u}}der}}\ and\ \bibinfo {author} {\bibfnamefont {M.}~\bibnamefont {Gerken}},\ }\bibfield  {title} {\bibinfo {title} {{FDTD} modelling of nanostructured {OLEDs}: analysis of simulation parameters for accurate radiation patterns},\ }\href {https://doi.org/10.1007/s11082-019-1838-4} {\bibfield  {journal} {\bibinfo  {journal} {Optical and Quantum Electronics}\ }\textbf {\bibinfo {volume} {51}},\ \bibinfo {pages} {139} (\bibinfo {year} {2019})}\BibitemShut {NoStop}%
\bibitem [{\citenamefont {{Ansys Inc.}}(2021)}]{Ansys_dipole_2026}%
  \BibitemOpen
  \bibfield  {author} {\bibinfo {author} {\bibnamefont {{Ansys Inc.}}},\ }\href {https://optics.ansys.com/hc/en-us/articles/1500006080761-Incoherent-unpolarized-dipole} {\bibinfo {title} {Incoherent unpolarized dipole}} (\bibinfo {year} {2021}),\ \bibinfo {note} {[Accessed: 4-August-2026]}\BibitemShut {NoStop}%
\bibitem [{\citenamefont {Dutta}\ \emph {et~al.}(2026)\citenamefont {Dutta}, \citenamefont {Siltanen}, \citenamefont {Daskalakis},\ and\ \citenamefont {Toppari}}]{dataset_2026}%
  \BibitemOpen
  \bibfield  {author} {\bibinfo {author} {\bibfnamefont {A.}~\bibnamefont {Dutta}}, \bibinfo {author} {\bibfnamefont {O.}~\bibnamefont {Siltanen}}, \bibinfo {author} {\bibfnamefont {K.}~\bibnamefont {Daskalakis}},\ and\ \bibinfo {author} {\bibfnamefont {J.}~\bibnamefont {Toppari}},\ }\href {https://doi.org/10.5281/zenodo.25653031} {\bibinfo {title} {Dataset for 'all-organic epsilon-negative optical metasurface can enhance its own emission'}} (\bibinfo {year} {2026}),\ \bibinfo {note} {https://doi.org/10.5281/zenodo.25653031}\BibitemShut {NoStop}%
\bibitem [{\citenamefont {{Ansys Inc.}}(2026{\natexlab{a}})}]{Ansyslumerical_fdtd_2026}%
  \BibitemOpen
  \bibfield  {author} {\bibinfo {author} {\bibnamefont {{Ansys Inc.}}},\ }\href {https://ansys.synopsys.com/products/optics/fdtd} {\bibinfo {title} {Ansys {L}umerical {FDTD}}} (\bibinfo {year} {2026}{\natexlab{a}})\BibitemShut {NoStop}%
\bibitem [{\citenamefont {{Ansys Inc.}}(2026{\natexlab{b}})}]{Ansys_fdtd_manual}%
  \BibitemOpen
  \bibfield  {author} {\bibinfo {author} {\bibnamefont {{Ansys Inc.}}},\ }\href {https://optics.ansys.com/hc/en-us/articles/360033154434-FDTD-product-reference-manual} {\bibinfo {title} {{FDTD} product reference manual}} (\bibinfo {year} {2026}{\natexlab{b}}),\ \bibinfo {note} {[Accessed: 4-August-2026]}\BibitemShut {NoStop}%
\bibitem [{\citenamefont {Johnson}\ and\ \citenamefont {Christy}(1972)}]{Johnson_PRB_1972}%
  \BibitemOpen
  \bibfield  {author} {\bibinfo {author} {\bibfnamefont {P.~B.}\ \bibnamefont {Johnson}}\ and\ \bibinfo {author} {\bibfnamefont {R.~W.}\ \bibnamefont {Christy}},\ }\bibfield  {title} {\bibinfo {title} {Optical constants of the noble metals},\ }\href {https://doi.org/10.1103/PhysRevB.6.4370} {\bibfield  {journal} {\bibinfo  {journal} {Phys. Rev. B}\ }\textbf {\bibinfo {volume} {6}},\ \bibinfo {pages} {4370} (\bibinfo {year} {1972})}\BibitemShut {NoStop}%
\end{thebibliography}
\end{document}